\documentclass[final,5p,times,twocolumn,authoryear]{elsarticle}
\usepackage[T1]{fontenc}
\usepackage{courier,placeins,balance}
\usepackage{amsmath,amssymb,bm,booktabs,array,microtype,url}
\usepackage{xcolor}
\usepackage[
    colorlinks=true,
    citecolor=magenta,
    linkcolor=magenta,
    urlcolor=magenta,
    pdfusetitle=false
]{hyperref}
\hypersetup{pdftitle={Topology-aware machine learning of critical-point manifolds in black-hole accretion. I. Bondi and low-angular-momentum flows},pdfauthor={Samik Mitra, Aniket Nath, Ramananda Santra}}
\graphicspath{{figures/}}

\newcommand{\Mach}{\mathcal{M}}
\newcommand{\calE}{\mathcal{E}}
\newcommand{\PhiK}{\Phi_{\rm K}^{\rm eff}}
\newcommand{\vect}[1]{\bm{#1}}
\newcommand{\dd}{\mathrm{d}}
\newcommand{\LambdaB}{\Lambda_{\rm B}}

\newcolumntype{L}[1]{>{\raggedright\arraybackslash}p{#1}}
\newcommand{\tabgroup}[2]{\multicolumn{#1}{@{}l}{\textit{#2}}\\}
\newcommand{\best}[1]{{\bfseries\boldmath #1}}
\newcommand{\tin}{\hspace*{0.8em}}
\newcommand{\tch}[1]{{\renewcommand{\arraystretch}{1.0}\begin{tabular}[b]{@{}c@{}}#1\end{tabular}}}
\biboptions{authoryear,round}
\journal{Astronomy $\&$ Computing}
\begin{document}
\begin{frontmatter}
\title{Topology-aware machine learning of critical-point manifolds in black-hole accretion. I. Bondi and low-angular-momentum flows}
\author[icts]{Samik Mitra\corref{cor1}}
\ead{samik.mitra@icts.res.in}
\author[icts]{Aniket Nath}
\author[icts]{Ramananda Santra}
\cortext[cor1]{Corresponding author}
\affiliation[icts]{organization={International Centre for Theoretical Sciences, Tata Institute of Fundamental Research},
city={Bengaluru}, postcode={560089}, state={Karnataka}, country={India}}

\begin{abstract}
Gas accreting onto a black hole normally passes through a sonic point, or through magnetosonic points if the flow is magnetised. In rotating low-angular-momentum flows, the competition between gravity, pressure and centrifugal support can produce several critical points. Finding their number and location is the first step in constructing transonic accretion solutions. We investigate how machine learning can simplify this step using Bondi accretion and 18,000 semi-analytical sub-Keplerian models in a Kerr effective potential. The intersections of the critical-energy curve with the Bernoulli parameter determine the critical radii, while its gradient distinguishes saddle-type and spiral-type (O-type) points. Among seven classification methods, a multilayer perceptron gives the best results. Predicting the number of critical points first and using separate neural networks to estimate the ordered radii of each family recovers the correct number and character, with every radius within 10 per cent of the direct value, for 99.3 per cent of models in three independent catalogues. A single neural network and the finer classical tabulation reach 97.6 and 97.9 per cent, respectively. Additional calculations guided by classifier uncertainty reduce the classification error from 1.11 to 0.43 per cent, compared with 0.99 per cent for random sampling. After training and calibration, predictions from the multilayer perceptron and Extra Trees guide numerical refinement and require 18--21 times fewer critical-energy evaluations than the adopted direct search on the test samples. This approach can be tested in more expensive transonic and transmagnetosonic accretion calculations.
\end{abstract}

\end{frontmatter}

\section{Introduction}
\label{sec:intro}
Accretion onto black holes powers some of the most luminous sources in the Universe. Gas that falls towards the hole converts gravitational binding energy into heat, bulk kinetic energy, magnetic energy and radiation \citep{FrankKingRaine2002}. The structure of the inflow sets where the gas is heated, how fast it reaches the horizon, and whether part of it is diverted into outflows or decelerated in shocks. Stationary semi-analytical models remain useful alongside time-dependent simulations because they keep only a few physical terms. They connect gravity, pressure, rotation and the conserved fluxes directly to the family of possible accretion solutions \citep{Bondi1952,Michel1972,Chakrabarti1989,NarayanYi1995}.

A stationary inflow must change from subsonic motion far from the black hole to supersonic motion near the horizon. The equation for the radial velocity gradient contains a denominator that vanishes where the inflow speed equals the sound speed. At such a radius the gradient remains finite only if the numerator also vanishes. A radius where this happens is a critical point, and a flow that passes smoothly through it is transonic. In a magnetised flow the corresponding transitions occur at the magnetosonic speeds, and the flow is trans-magnetosonic \citep{Takahashi2002,Takahashi2006,Mitra2022,MitraDas2024}.

Spherical accretion shows the simplest version of this requirement \citep{Bondi1952}. For given conditions at large radius, steady inflow conserves the mass flux and the Bernoulli constant. For small accretion rates there is one solution that is subsonic everywhere and one that is supersonic everywhere. For large accretion rates no solution covers all radii. Only one intermediate value allows the subsonic solution from large radius to meet the supersonic solution at the sonic point, so the accretion rate is an eigenvalue of the problem.

Rotation makes the problem richer. In a sub-Keplerian, or low-angular-momentum, flow the angular momentum is too small to support the gas in circular orbits but large enough to change the radial force balance. The competition between gravity, the pressure gradient and centrifugal support can create several critical radii, usually called the inner, middle and outer critical points \citep{LiangThompson1980,AbramowiczZurek1981,Fukue1987,Chakrabarti1989}. At a saddle two stationary solutions cross and a transonic flow can pass through the point. At a spiral-type (O-type) point of the inviscid flow, nearby stationary solutions form closed curves around the point. The saddle, nodal and spiral terminology used in accretion theory is discussed in Sec.~\ref{sec:character}. Several critical points are the precondition for several transonic solutions and, when the conservation and entropy conditions allow it, for a standing shock between them \citep{Chakrabarti1989,Chakrabarti1996,DasSarkar2018,Sarkar2018}. Shocked low-angular-momentum solutions of this kind have been used to interpret core radio emission from black-hole sources and weak-to-moderate X-ray flares from Sgr~A$^\ast$, and they persist in general relativistic magnetohydrodynamic flows around rotating black holes \citep{Das2022,MitraDas2024,Mitra2026}. Spin changes this structure through the coupling between the black hole and the angular momentum of the gas \citep{BaraiDasWiita2004,FukumuraTsuruta2004,Das2015}.

Finding the critical points is the first step in constructing transonic accretion solutions. A survey of black-hole spin, angular momentum, Bernoulli parameter and pressure law requires this calculation for every choice of parameters. The number of critical points is not known in advance. Two neighbouring critical radii can approach one another and disappear, a new pair can appear, or a critical point can leave the admissible radial interval. In our models we find zero to three critical radii. Although the direct search is inexpensive here, locating the critical points and integrating the flow can be much more demanding in viscous, conductive, radiative or magnetised models \citep{Mitra2022,Mitra2023,Nazari2024,MitraDas2024}. We therefore investigate whether machine learning (ML) can help locate the critical points and reduce the number of numerical calculations required in a large parameter survey.

Neural networks and other ML methods can approximate the relation between the physical parameters and the results of a numerical calculation. Physics-informed neural networks (PINNs) learn a solution by including the residual of the governing equations in the training loss \citep{Raissi2019}. Neural operators learn maps between functions \citep{Li2021,Kovachki2023}. Astrophysical emulators and simulation-based inference have also been used to relate physical parameters to simulated quantities \citep{VillaescusaNavarro2021,Jamieson2023,Cranmer2020}. Learned models have been used to identify qualitative changes in nonlinear dynamical systems \citep{HaoZheng2022}. In our problem the number of critical radii changes with the accretion parameters. We do not seek to learn an entire radial solution. Instead, we use the directly calculated critical points to train models that identify how many radii exist and estimate their locations. The predictions can then guide a numerical search using the original accretion equations.

The structure of multiple critical points in inviscid accretion is well established \citep{Chaudhury2006,Goswami2007,Agarwal2012}. We examine how this structure can guide the choice of ML method. We use topology to describe the number, radial order and character of the admissible critical points. Within a family of solutions with the same number of critical points, each ordered radius varies smoothly away from the boundaries where the number changes. This motivates a two-step calculation. We first use a classifier to predict the number of critical points. We then use a separate regressor for each nonempty family to estimate its ordered radii. The critical-point character is obtained from the accretion equations (Sec.~\ref{sec:character}), rather than requiring an additional neural network in the present model.

We compare seven classification methods, namely logistic regression, $k$-nearest neighbours, support-vector machines, random forests, Extra Trees, histogram gradient boosting and a multilayer perceptron (MLP). The MLP is a feed-forward neural network and gives the highest overall classification accuracy and the lowest log loss among these seven methods. For predicting the critical radii, we compare standard regression methods with neural networks trained separately for each family. The latter give the most accurate complete critical-point sets. We also compare this approach with a single neural network that predicts the number and radii together and with a conventional interpolation of tabulated critical-energy curves. Finally, we use the MLP and Extra Trees to supply starting values for numerical root finding. When a prediction is uncertain or refinement fails, we return to the full direct calculation. In this way ML assists the numerical solution without replacing the accretion equations.

We use Bondi accretion to illustrate the selection of a transonic solution and the semi-analytical conical sub-Keplerian model of \citet{Dihingia2018} to study multiple critical points in a Kerr effective potential. We also consider a second barotropic pressure contribution to examine the effect of changing the pressure law. These models allow the predicted critical points to be compared directly with the numerical solution. The present work is restricted to locating the critical points and does not determine which of them connect the physical boundaries or admit standing shocks. We ask whether ML can reconstruct their number and locations, identify where new direct calculations are most useful, and reduce the numerical work needed for subsequent accretion models. Section~\ref{sec:physics} introduces the accretion models. Section~\ref{sec:methods} describes the numerical and ML methods, Sec.~\ref{sec:results} presents the results, and Secs.~\ref{sec:discussion} and \ref{sec:conclusions} discuss their implications for more general accretion flows.

\section{Critical points of the accretion flows}
\label{sec:physics}

\subsection{Spherical Bondi accretion and the transonic eigenvalue}
\label{sec:bondi}
We begin with spherical accretion because it shows, in the simplest setting, how the structure of a stationary solution family changes with one parameter. The gas is polytropic with adiabatic index $\gamma$ and flows radially inwards with speed $u$ towards a point mass $M$. Mass conservation fixes the accretion rate $\dot M$. Energy conservation along the flow fixes the Bernoulli constant, which is the sum of the specific kinetic energy, the specific enthalpy and the gravitational potential $-GM/r$, where $G$ is the gravitational constant and $r$ the radius. If the gas is at rest at large radius with sound speed $c_{{\rm s},\infty}$, the two conserved quantities are
\begin{equation}
 \dot M=4\pi r^2\rho u,
 \qquad
 \frac{u^2}{2}+\frac{c_{\rm s}^2}{\gamma-1}-\frac{GM}{r}
 =\frac{c_{{\rm s},\infty}^2}{\gamma-1},
\end{equation}
where $\rho$ is the density and $c_{\rm s}$ the local sound speed. We measure radius in units of $r_{\rm B}=GM/c_{{\rm s},\infty}^2$ and write $x=r/r_{\rm B}$, $w=u/c_{{\rm s},\infty}$ and $y=\rho/\rho_\infty$, where $\rho_\infty$ is the density at large radius. The dimensionless mass flux is then $\LambdaB=x^2yw$, and the Bernoulli equation becomes
\begin{equation}
 F_{\rm B}(w;x,\LambdaB,\gamma)=
 \frac{w^2}{2}+\frac{y^{\gamma-1}-1}{\gamma-1}-\frac1x=0,
 \qquad y=\frac{\LambdaB}{x^2w}.
 \label{eq:bondi_implicit}
\end{equation}
For a chosen $\LambdaB$, Eq.~(\ref{eq:bondi_implicit}) gives the possible inflow speeds at each radius. Joining these values from one radius to the next gives the possible stationary solutions. A solution can change smoothly from subsonic to supersonic motion only where the velocity gradient stays finite at Mach number $\Mach=1$, where $\Mach$ is the ratio of the radial speed to the local sound speed. This condition fixes both the sonic radius $x_{\rm c}$ and the transonic mass flux $\Lambda_{{\rm B},\rm c}$,
\begin{equation}
 x_{\rm c}=\frac{5-3\gamma}{4},\qquad
 \Lambda_{{\rm B},\rm c}=2^{-\frac{\gamma+1}{2(\gamma-1)}}
 \left(\frac{5-3\gamma}{4}\right)^{-\frac{5-3\gamma}{2(\gamma-1)}}.
\end{equation}
For $\gamma=4/3$, $x_{\rm c}=1/4$ and $\Lambda_{{\rm B},\rm c}=2^{-1/2}$. The value $\Lambda_{{\rm B},\rm c}$ is the transonic eigenvalue. It is the only mass flux for which gas that starts subsonic at large radius can reach the centre supersonically along a single smooth solution.

\begin{figure*}[!t]
\centering
\includegraphics[width=\textwidth]{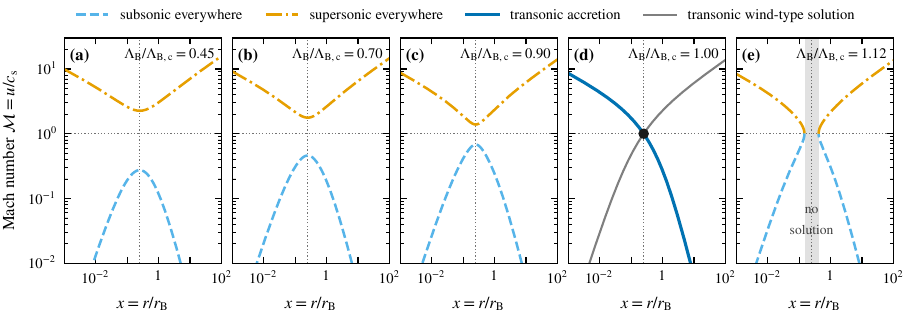}
\caption{Bondi accretion for $\gamma=4/3$ as the mass flux approaches the transonic eigenvalue $\Lambda_{{\rm B},\rm c}$. Panels (a)--(c) use $\LambdaB/\Lambda_{{\rm B},\rm c}=0.45$, 0.70 and 0.90. The solution that is subsonic everywhere (dashed) and the solution that is supersonic everywhere (dash-dotted) approach each other near the sonic radius but do not meet. Panel (d) uses the eigenvalue. The two cross at the sonic point $(x_{\rm c},\Mach)=(1/4,1)$, marked by the filled circle, and form the transonic accretion solution (thick solid line) and the wind-type transonic solution (thin grey line). Panel (e) uses $\LambdaB/\Lambda_{{\rm B},\rm c}=1.12$. The shaded interval contains no real stationary solution. In this panel the dashed and dash-dotted lines are the subsonic and supersonic parts of two folded curves, each of which turns back at $\Mach=1$ at the edge of the shaded interval. The dotted lines mark $\Mach=1$ and $x_{\rm c}=1/4$.}
\label{fig:bondi}
\end{figure*}

Fig.~\ref{fig:bondi} follows this solution as the mass flux approaches its eigenvalue. In panels (a)--(c), with $\LambdaB<\Lambda_{{\rm B},\rm c}$, there are two separate solutions at every radius. One is subsonic everywhere and the other is supersonic everywhere. They come closest near $x_{\rm c}$, and the gap narrows as $\LambdaB$ increases. In panel (d) the gap closes. The two solutions cross at the sonic point $(x_{\rm c},\Mach)=(1/4,1)$ and rearrange into the transonic accretion solution, subsonic outside $x_{\rm c}$ and supersonic inside, and the wind-type transonic solution, which behaves in the opposite way. In panel (e), with $\LambdaB>\Lambda_{{\rm B},\rm c}$, Eq.~(\ref{eq:bondi_implicit}) has no real solution over a finite interval around $x_{\rm c}$. Each curve reaches $\Mach=1$ with an infinite velocity gradient and turns back, so it cannot describe a stationary inflow that reaches the centre. The physical solution is therefore selected by how the solution curves join, not by the existence of a root at any one radius. A small change in one parameter changes the qualitative structure of the whole family. Rotating flows show the same behaviour with several critical points instead of one.

\subsection{Sub-Keplerian flow in a Kerr effective potential}
\label{sec:kerr}
We next add rotation. The model is a semi-analytical conical sub-Keplerian flow in the Kerr effective potential of \citet{Dihingia2018}. The gas moves in the equatorial plane with constant specific angular momentum and an opening angle that does not change with radius. Black-hole spin and the coupling between spin and angular momentum enter through the effective potential. The model keeps gravity, gas pressure, centrifugal support and the conserved Bernoulli parameter. It does not include vertical equilibrium, viscosity, cooling, magnetic fields or a fully relativistic treatment of the thermodynamics. The Bernoulli relation below is Newtonian in form, so the model does not require the radial inflow speed $v$ to stay below the speed of light $c$, and $v$ can exceed $c$ close to the horizon. Within the adopted equations this happens only along the continued inner solutions and not at the critical points themselves, whose sonic speeds stay below $0.51c$ in every sampled model. A fully relativistic treatment would in general also move the critical points, so the critical radii found here are those of the adopted model. The model is therefore a simplified one, chosen because the targeted convergence tests give fractional radius agreement better than $10^{-7}$ (Table~\ref{tab:convergence_main}).

We use geometrised units $G=M=c=1$ in this section, where $M$ is now the black-hole mass, so radii are measured in $GM/c^2$ and speeds in units of $c$. The dimensionless black-hole spin is $a_k$, and the horizon lies at $r_+=1+(1-a_k^2)^{1/2}$. The specific angular momentum is $\ell=-u_\phi/u_t$ in units of $GM/c$, where $u_\phi$ and $u_t$ are the covariant azimuthal and time components of the four-velocity. The radial speed $v$ is positive for inflow. With
\begin{equation}
 \Delta=r^2-2r+a_k^2,
 \qquad
 D_{\rm K}=a_k^2(r+2)-4a_k\ell+r^3-\ell^2(r-2),
\end{equation}
where $\Delta$ is the radial metric function of the Kerr geometry and $D_{\rm K}$ collects the spin and angular-momentum terms of the potential, the effective potential of \citet{Dihingia2018} is
\begin{equation}
 \PhiK(r;\ell,a_k)=\frac12\ln\left(\frac{r\Delta}{D_{\rm K}}\right).
 \label{eq:kerr_potential}
\end{equation}
This potential combines the gravitational attraction of the black hole with the centrifugal barrier produced by $\ell$. Its radial gradient $\partial_r\PhiK$ is the net inward force per unit mass. Where centrifugal support is strong, this force is reduced, and in some regions it changes sign.

A stationary adiabatic flow has two conserved quantities. The Bernoulli parameter $\calE$ is the specific energy of the gas, made up of kinetic energy, enthalpy and effective potential energy. The entropy-accretion rate $\dot{\mathcal M}$ combines the mass flux with the adiabatic relation between density and sound speed, and is constant along a solution without shocks. For the conical flow,
\begin{equation}
 \calE=\frac{v^2}{2}+\frac{c_{\rm s}^2}{\gamma-1}+\PhiK,
 \qquad
 \dot{\mathcal M}=r^2v c_{\rm s}^{2/(\gamma-1)}.
 \label{eq:kerr_integrals}
\end{equation}
Differentiating both relations with respect to radius and eliminating the derivative of $c_{\rm s}$ gives the radial velocity gradient,
\begin{equation}
 \frac{\dd v}{\dd r}=
 \frac{v\left(2c_{\rm s}^2/r-\partial_r\PhiK\right)}{v^2-c_{\rm s}^2}.
 \label{eq:wind}
\end{equation}
The numerator compares the outward push of the pressure gradient, through the term $2c_{\rm s}^2/r$, with the inward force $\partial_r\PhiK$. The denominator vanishes where the inflow speed equals the sound speed. If the denominator vanished while the numerator stayed finite, the velocity gradient would diverge and the solution would fold back on itself, as in Fig.~\ref{fig:bondi}(e). A stationary solution can therefore pass smoothly through the sonic speed only at a radius where the numerator and denominator vanish together. Quantities evaluated at such a critical radius $r_{\rm c}$ carry the subscript c, and the critical-point conditions are
\begin{equation}
 v_{\rm c}^2=c_{{\rm s},\rm c}^2=
 \frac{r_{\rm c}}{2}\left.\partial_r\PhiK\right|_{r_{\rm c}}.
 \label{eq:critical_speed}
\end{equation}
The sonic speed at a critical radius is therefore fixed by the local force balance alone. The Mach number is now $\Mach=v/c_{\rm s}$.

\subsection{The critical-energy curve and admissible critical points}
\label{sec:critical_energy}
To find where critical points can occur for a given Bernoulli parameter, we substitute Eq.~(\ref{eq:critical_speed}) into the Bernoulli relation. At each radius this gives the energy that a flow must have in order to be sonic exactly there. We call this the critical-energy curve,
\begin{equation}
 \calE_{\rm c}(r)=
 \left(\frac12+\frac{1}{\gamma-1}\right)
 \frac{r}{2}\partial_r\PhiK+\PhiK.
 \label{eq:critical_energy}
\end{equation}
A flow with Bernoulli parameter $\calE$ can have a critical point at every radius where $\calE_{\rm c}(r)=\calE$. For fixed $(a_k,\ell,\gamma)$, the candidate critical radii are therefore the intersections of the curve $\calE_{\rm c}(r)$ with the horizontal level $\calE$. Changing the flow parameters moves and reshapes the curve, so the number of intersections changes. At large radius,
\begin{equation}
 \calE_{\rm c}(r)=\frac{A_\gamma}{r}+\mathcal{O}(r^{-2}),
 \qquad A_\gamma=\frac{1}{2(\gamma-1)}-\frac34,
\end{equation}
and $A_\gamma>0$ throughout $4/3\leq\gamma\leq1.60$. In the large-radius limit a sufficiently small positive $\calE$ produces an outer critical point at $r\simeq A_\gamma/\calE$. For the smallest Bernoulli parameter sampled, $\calE=10^{-4.5}$, this radius is below $2.4\times10^4\,GM/c^2$. We search from $r_++10^{-3}$ to $10^6$ in units of $GM/c^2$.

Not every intersection is physically admissible. A retained critical point must lie outside the horizon and must keep the argument of the logarithm in Eq.~(\ref{eq:kerr_potential}) positive. Its sonic speed from Eq.~(\ref{eq:critical_speed}) must be real, which requires a net inward force, and must be below the speed of light. These requirements are
\begin{equation}
 r_{\rm c}>r_+,\qquad D_{\rm K}(r_{\rm c})>0,\qquad 0<v_{\rm c}^2=c_{{\rm s},\rm c}^2<1.
 \label{eq:physical_cuts}
\end{equation}
We write $N_{\rm c}$ for the number of admissible critical points of a model and label their radii in increasing order as $r_{{\rm c},1}<\dots<r_{{\rm c},N_{\rm c}}$. The number of admissible critical points can change in two ways. Where the level $\calE$ passes through a local maximum or minimum of $\calE_{\rm c}(r)$, two neighbouring critical radii approach one another, join into a single double root, and then disappear. A critical point can also cross an admissibility boundary in Eq.~(\ref{eq:physical_cuts}). In the sampled models the second route produces the two-point families, in which the inner saddle has been removed and only a spiral-type point and an outer saddle-type point remain.

\subsection{Saddle-type, nodal-type and spiral-type critical points}
\label{sec:character}
The location of a critical point does not yet tell us how a stationary solution behaves there. To find this, we expand Eq.~(\ref{eq:wind}) about $r_{\rm c}$. Since both numerator and denominator vanish, the slope $s=(\dd v/\dd r)_{\rm c}$ follows from l'H\^opital's rule,
\begin{equation}
 (\gamma+1)s^2+
 \frac{4(\gamma-1)c_{{\rm s},\rm c}}{r_{\rm c}}s+
 \left[\frac{(4\gamma-2)c_{{\rm s},\rm c}^2}{r_{\rm c}^2}
 +\left.\partial_r^2\PhiK\right|_{r_{\rm c}}\right]=0.
 \label{eq:lhopital}
\end{equation}
In the conventional velocity-gradient classification of transonic accretion flows \citep{Mitra2022,Dihingia2019Shocks}, two distinct real slopes of opposite signs give a saddle-type (X-type) label. Real slopes of the same nonzero sign give a nodal-type (N-type) label, and complex slopes give a spiral-type (O-type) label. A repeated slope occurs when the discriminant is zero. A zero slope with a nonzero discriminant is a boundary of the sign-based classification and need not indicate dynamical degeneracy. These labels describe the slopes in the $(r,v)$ plane. To establish the dynamical character of a critical point, we also write the wind equation as an autonomous system at fixed Bernoulli parameter. The sound speed is then
\begin{equation}
 c_{\rm s}^2=(\gamma-1)(\calE-v^2/2-\PhiK).
\end{equation}
With an auxiliary parameter $\tau$ (not physical time),
\begin{align}
 \frac{\dd r}{\dd\tau}&=v^2-c_{\rm s}^2,\\
 \frac{\dd v}{\dd\tau}&=v(2c_{\rm s}^2/r-\partial_r\PhiK).
\end{align}
Linearizing at $(r_{\rm c},v_{\rm c})$ gives the Jacobian
\begin{equation}
 \mathbf J_{\rm c}=\begin{pmatrix}
 A & (\gamma+1)v_{\rm c}\\
 -v_{\rm c}B & -A
 \end{pmatrix},
 \label{eq:critical_jacobian}
\end{equation}
where
\begin{align}
 A&=\frac{2(\gamma-1)v_{\rm c}^2}{r_{\rm c}},\\
 B&=\frac{(4\gamma-2)v_{\rm c}^2}{r_{\rm c}^2}
 +\left.\partial_r^2\PhiK\right|_{r_{\rm c}}.
\end{align}
The trace is zero. If $\mathcal D_{\rm c}$ denotes the discriminant of Eq.~(\ref{eq:lhopital}), the two eigenvalues obey $\lambda_\pm^2=v_{\rm c}^2\mathcal D_{\rm c}/4$. Substituting Eq.~(\ref{eq:critical_speed}) gives
\begin{align}
 \mathcal D_{\rm c}&=-\frac{16(\gamma-1)}{r_{\rm c}}
 \left.\frac{\dd\calE_{\rm c}}{\dd r}\right|_{r_{\rm c}},\\
 \lambda_\pm^2&=-\frac{4(\gamma-1)v_{\rm c}^2}{r_{\rm c}}
 \left.\frac{\dd\calE_{\rm c}}{\dd r}\right|_{r_{\rm c}}.
 \label{eq:critical_eigenvalues}
\end{align}
A negative gradient of the critical-energy curve gives two real eigenvalues of opposite signs, so the point is a saddle. A positive gradient gives purely imaginary eigenvalues. At fixed $\calE$, let $F=\ln\dot{\mathcal M}$, where $\dot{\mathcal M}(r,v)$ is given by Eq.~(\ref{eq:kerr_integrals}). The autonomous vector field is $vc_{\rm s}^2(-\partial_v F,\partial_r F)$. The Hessian of $F$ at a nondegenerate critical point with imaginary eigenvalues is definite. The neighbouring level curves are therefore closed. We call these spiral-type (O-type) points, following the accretion terminology. Mathematically they are centers, with closed neighbouring trajectories rather than spiralling trajectories \citep{Chakrabarti1990,Chaudhury2006,Goswami2007}.

The signs of the two velocity slopes need not agree with the signs of the two eigenvalues. For a real slope $s$, the corresponding eigenvalue is $\lambda=A+(\gamma+1)v_{\rm c}s$. Differentiating the entropy-accretion integral also gives the Mach-number gradient at the sonic point,
\begin{equation}
 \left.\frac{\dd\Mach}{\dd r}\right|_{\rm c}
 =\frac{\gamma+1}{2v_{\rm c}}s+\frac{\gamma-1}{r_{\rm c}}
 =\frac{\lambda}{2v_{\rm c}^2}.
 \label{eq:mach_slope_character}
\end{equation}
Thus the two real directions at a saddle describe the accretion-type and wind-type sonic crossings even when their velocity gradients have the same sign. The same-sign velocity gradients are conventionally termed nodal, but here the eigenvalues have opposite signs. A critical point with real eigenvalues of the same sign would require a nonzero trace. Viscosity or cooling can change the dynamical equations so that nodal and spiral points with nonzero trace become possible. We computed the eigenvalues for all 22,120 catalogue critical points. The trace is zero to a relative precision of $10^{-9}$. Table~\ref{tab:character_counts} compares the two classifications.

A degenerate point occurs where $\calE_{\rm c}'=0$ at an admissible root. No such point occurs in the catalogue within a relative tolerance of $10^{-10}$. Successive simple roots on a continuous admissible interval alternate in slope and hence in character. Across disconnected intervals this argument does not by itself establish the sequence. In all sampled single-pressure families, a one-point model has a saddle, a two-point model has an O-type point followed by a saddle, and a three-point model has the dynamical sequence saddle, O-type, saddle. We use this verified ordering to assign the dynamical character without a separate classifier. Radial order alone does not determine whether the two velocity gradients at a saddle have the same or opposite signs. The ordering does not establish which saddles connect the outer boundary to the horizon.

\begin{figure*}[!t]
\centering
\includegraphics[width=\textwidth]{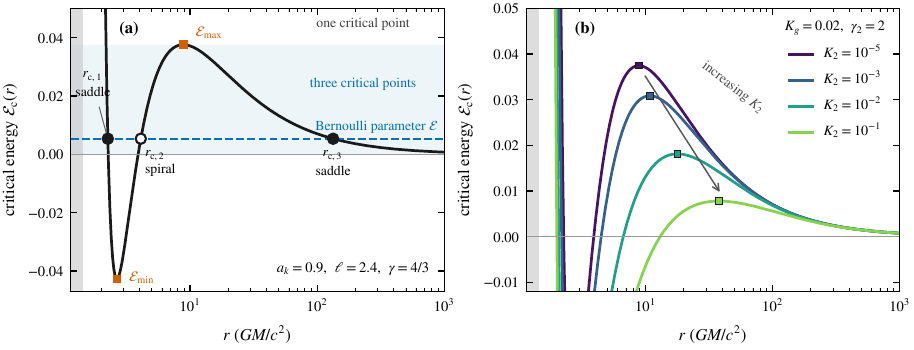}
\caption{Critical-energy curves for $(a_k,\ell,\gamma)=(0.9,2.4,4/3)$. In panel (a) the dashed line marks the Bernoulli parameter $\calE=5.356\times10^{-3}$, which intersects $\calE_{\rm c}(r)$ at the inner, middle and outer critical radii $r_{{\rm c},1}$, $r_{{\rm c},2}$ and $r_{{\rm c},3}$. Filled and open circles mark the saddle-type and spiral-type (O-type) points, respectively. Squares mark the local maximum and minimum of $\calE_{\rm c}$. Every Bernoulli level in the shaded band gives three critical points, and a level above the maximum gives one. Panel (b) adds the second barotropic pressure term of Section~\ref{sec:second_pressure} with $K_g=0.02$ and $\gamma_2=2$ for $K_2=10^{-5}$, $10^{-3}$, $10^{-2}$ and $10^{-1}$, and squares mark the maximum of each curve. The grey band in both panels lies inside the horizon.}
\label{fig:critical_curves}
\end{figure*}

At a nondegenerate extremum $r_*$ in the interior of an admissible interval, $\calE_{\rm c}'(r_*)=0$ and $\calE_{\rm c}''(r_*)\ne0$. Holding $(a_k,\ell,\gamma)$ fixed and writing $\calE_*=\calE_{\rm c}(r_*)$, we have
\begin{equation}
 \calE_{\rm c}(r)=\calE_*+\tfrac12\calE_{\rm c}''(r_*)(r-r_*)^2
 +\mathcal O((r-r_*)^3).
\end{equation}
On the side where $(\calE-\calE_*)/\calE_{\rm c}''(r_*)>0$, the two nearby roots have the leading separation
\begin{equation}
 \Delta r_{\rm c}\simeq 2\sqrt{\frac{2|\calE-\calE_*|}{|\calE_{\rm c}''(r_*)|}}.
 \label{eq:fold_separation}
\end{equation}
Their individual sensitivities obey
\begin{equation}
 \left|\frac{\dd r_{\rm c}}{\dd\calE}\right|
 \simeq \frac{1}{\sqrt{2|\calE_{\rm c}''(r_*)|\,|\calE-\calE_*|}}.
 \label{eq:fold_sensitivity}
\end{equation}
This is the generic saddle--center coalescence \citep{Agarwal2012}. It does not describe a root crossing an admissibility boundary. For the parameters in Fig.~\ref{fig:critical_curves}(a), direct evaluation gives $r_*=8.825734$, $\calE_*=0.037590686$ and $\calE_{\rm c}''(r_*)=-7.73292\times10^{-4}$ in the adopted units. At $\calE_*-\calE=10^{-4}$ and $10^{-6}$, the numerical separations are 1.019872 and 0.101715. Equation~(\ref{eq:fold_separation}) gives 1.017123 and 0.101712, respectively. The divergence in Eq.~(\ref{eq:fold_sensitivity}) explains why interpolation of individual radii is difficult near the boundary of a three-point family.

Fig.~\ref{fig:critical_curves} shows why the same kind of rotating flow can contain different numbers of critical points. In panel (a), for $(a_k,\ell,\gamma)=(0.9,2.4,4/3)$, the critical-energy curve has a local minimum close to the black hole and a local maximum at $r\approx9\,GM/c^2$. A Bernoulli level between zero and the maximum cuts the curve three times, at an inner saddle-type point, a middle spiral-type point and an outer saddle-type point. A level above the maximum cuts the curve only once, close to the black hole. Raising $\calE$ through the maximum therefore makes the middle and outer critical points approach one another, join and disappear. Changing $\ell$ or $a_k$ moves the extrema and therefore moves the boundaries between the one- and three-point families. Panel (b) shows the same curve after the second barotropic pressure term of Section~\ref{sec:second_pressure} is added. As the second pressure contribution increases, the maximum becomes lower and moves outwards, so at this angular momentum the range of Bernoulli parameter below the maximum becomes narrower.

\subsection{From critical points to complete transonic solutions}
\label{sec:solutions}
\begin{figure*}[!t]
\centering
\includegraphics[width=\textwidth]{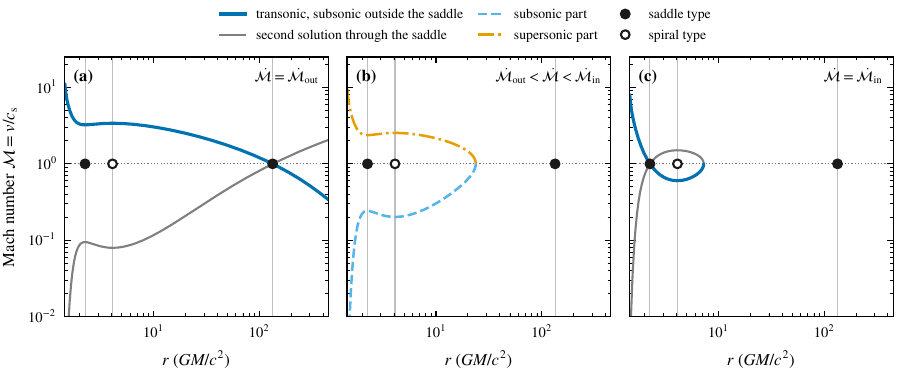}
\caption{Radial solutions for $(a_k,\ell,\calE,\gamma)=(0.9,2.4,5.356\times10^{-3},4/3)$, drawn as curves of constant Bernoulli parameter and entropy-accretion rate in the plane of radius and Mach number $\Mach=v/c_{\rm s}$. The same three critical radii are marked in every panel (vertical lines), with saddle-type points shown as filled circles and the spiral-type (O-type) point as an open circle. Panel (a) uses the entropy-accretion rate $\dot{\mathcal M}_{\rm out}$ of the outer saddle. The thick line is subsonic outside the saddle and supersonic inside it, and reaches the horizon. Panel (b) uses an intermediate value, $\dot{\mathcal M}=(\dot{\mathcal M}_{\rm in}\dot{\mathcal M}_{\rm out})^{1/2}$, which gives no smooth transonic solution. Panel (c) uses the value $\dot{\mathcal M}_{\rm in}$ of the inner saddle. The solutions through this saddle remain at small radius and one encloses the middle spiral-type point. The horizontal dotted line marks $\Mach=1$.}
\label{fig:kerr_branches}
\end{figure*}

A list of critical points does not by itself determine the accretion solution. Fig.~\ref{fig:kerr_branches} uses the three-point model of Fig.~\ref{fig:critical_curves}(a), so the same three critical radii are present in every panel. The panels differ only in the entropy-accretion rate. We write $\dot{\mathcal M}_{\rm out}$ and $\dot{\mathcal M}_{\rm in}$ for the values at which a solution passes through the outer and inner saddles. In panel (a), with $\dot{\mathcal M}=\dot{\mathcal M}_{\rm out}$, gas that is subsonic at large radius crosses the outer saddle and continues supersonically to the horizon. In panel (b) an intermediate value leaves a subsonic and a supersonic curve that join at $r\approx24\,GM/c^2$ with an infinite gradient, so neither describes an inflow from large radius. In panel (c), with $\dot{\mathcal M}=\dot{\mathcal M}_{\rm in}$, the solutions pass through the inner saddle. For this choice of parameters they do not extend to large radius, and one of them forms a closed loop around the middle spiral-type point. Gas could reach the inner solution from large radius only through a shock, which would require the additional conditions discussed in Section~\ref{sec:intro}. Only one of the three panels therefore contains a smooth solution that connects large radius to the horizon, although all three contain the same critical points.

\subsection{Flow with a second barotropic pressure term}
\label{sec:second_pressure}
The critical-point structure also depends on the pressure law, because the pressure law sets the characteristic speed in the denominator of the velocity-gradient equation. To test this dependence without the additional dynamics of magnetohydrodynamics, we add a second barotropic pressure term with its own polytropic index,
\begin{equation}
 p_g=K_g\rho^\gamma,\qquad p_2=K_2\rho^{\gamma_2}.
\end{equation}
Here $p_g$ is the gas pressure, with polytropic constant $K_g$ and adiabatic index $\gamma$, and $p_2$ is the second component, with constant $K_2$ and index $\gamma_2$. We measure density in units of a reference density $\rho_0$ and pressure in units of $\rho_0c^2$, so $K_g$ and $K_2$ are dimensionless. Replacing $\rho_0$ by $\lambda\rho_0$ multiplies $K_g$ by $\lambda^{\gamma-1}$ and $K_2$ by $\lambda^{\gamma_2-1}$ and leaves every critical point unchanged, which we have checked numerically. Only the combination $K_2K_g^{-(\gamma_2-1)/(\gamma-1)}$ is therefore physical, and fixing $K_g$ fixes $\rho_0$.
The effective characteristic speed is then
\begin{equation}
 c_{\rm eff}^2=\frac{\dd(p_g+p_2)}{\dd\rho}
 =\gamma K_g\rho^{\gamma-1}+\gamma_2K_2\rho^{\gamma_2-1},
\end{equation}
and the Bernoulli parameter becomes
\begin{equation}
 \calE=\frac{v^2}{2}+
 \frac{\gamma K_g}{\gamma-1}\rho^{\gamma-1}+
 \frac{\gamma_2K_2}{\gamma_2-1}\rho^{\gamma_2-1}+\PhiK.
 \label{eq:two_pressure_energy}
\end{equation}
With the conical mass flux $r^2\rho v$ conserved, the critical condition becomes $v_{\rm c}^2=c_{{\rm eff},\rm c}^2=(r_{\rm c}/2)\partial_r\PhiK$. At each radius this condition fixes the critical density $\rho_{\rm c}$, and substituting $\rho_{\rm c}$ and $v_{\rm c}$ into Eq.~(\ref{eq:two_pressure_energy}) gives the critical-energy curve $\calE_{\rm c}(r)$ for this pressure law. The term $p_2$ is not a magnetic pressure. It has no magnetic tension, no Maxwell stress, no induction equation, no magnetic-flux transport, no dissipation and no magnetic transport of angular momentum. Its purpose is to test how the learned calculation behaves when the effective pressure law and the characteristic speed are more complicated than in the single polytrope.

\section{Direct, tabulated and machine-learning calculations}
\label{sec:methods}

\subsection{Parameter ranges and model samples}
\label{sec:methods_samples}
Each sub-Keplerian model is specified by
\begin{equation}
 \vect\theta=(a_k,\ell,\log_{10}\calE,\gamma),
\end{equation}
with $0\leq a_k\leq0.998$, $1.2\leq\ell\leq4.8$, $-4.5\leq\log_{10}\calE\leq-0.8$ and $4/3\leq\gamma\leq1.60$. This first study is restricted to prograde rotation. The range of $\ell$ crosses the values at which centrifugal support creates several critical points. The upper limit on $\gamma$ stays below $5/3$, where the leading large-radius term of $\calE_{\rm c}(r)$ changes sign. We sample only positive Bernoulli parameters. Because $\PhiK\to0$ at large radius, gas supplied from large radius with a nonzero temperature has $\calE>0$, as in Bondi accretion, whereas a flow with $\calE<0$ is bound and cannot extend to large radius. A positive $\calE$ also gives the outer critical point at $r\simeq A_\gamma/\calE$ (Section~\ref{sec:critical_energy}). The range of $\calE$ is chosen to contain all four critical-point families, with outer critical radii up to about $2.4\times10^4\,GM/c^2$. A four-dimensional Latin-hypercube sample provides 18,000 models. The second-pressure sample contains 8,000 models with $0\leq a_k\leq0.998$, $1.4\leq\ell\leq4.5$, $-4.0\leq\log_{10}\calE\leq-1.0$ and $-5\leq\log_{10}K_2\leq-1$ at fixed $(K_g,\gamma,\gamma_2)=(0.02,4/3,2)$, which corresponds to $1.25\leq K_2K_g^{-3}\leq1.25\times10^4$. Table~\ref{tab:samples} lists every sample used in the paper.

\begin{table*}[!t]
\centering
\caption{Model samples used in this paper. All random samples are Latin hypercubes over the parameter ranges of Section~\ref{sec:methods_samples}, so that each parameter is sampled evenly, and the maps use regular grids. Every sample except the unselected candidate-pool points is solved with the direct calculation of Section~\ref{sec:methods_direct}. The entropy $H$ of the classifier probabilities is defined in Eq.~(\ref{eq:entropy}). The maps are drawn at $a_k=0$, 0.5 and 0.95 for the single polytrope and at $\log_{10}K_2=-4.5$, $-3.0$ and $-1.5$ for the second pressure term.}
\label{tab:samples}
\small\setlength{\tabcolsep}{4pt}
\begin{tabular}{@{}L{4.2cm} L{2.8cm} r L{3.5cm} L{3.3cm}@{}}
\toprule
Sample & Construction & Models & Purpose & Used in\\
\midrule
\tabgroup{5}{Sub-Keplerian flow with a single polytropic pressure}
\tin Main catalogue & Latin hypercube & 18,000 & 13,500 training, 4,500 reference holdout & Sections~\ref{sec:results_census}--\ref{sec:results_staged}\\
\tin Convergence tests & random and extreme models & 1,200\,+\,85 & radial resolution and outer boundary & Table~\ref{tab:convergence_main}\\
\tin Parameter-space maps & three $140\times140$ grids & 58,800 & direct and predicted $N_{\rm c}$ & Fig.~\ref{fig:nc_maps}\\[2pt]
\tabgroup{5}{Additions to the training sample}
\tin Candidate pools$^{a}$ & Latin hypercube & 6\,$\times$\,80,000 & ranked by the classifier entropy $H$ & Section~\ref{sec:methods_addition}\\
\tin Uncertainty-selected models & 4,000 largest $H$ + 2,000 weighted draws & 6\,$\times$\,6,000 & added to training & Table~\ref{tab:placement_main}\\
\tin Random models from the pools & uniform draw from each pool & 5\,$\times$\,6,000 & paired with the selected models & Table~\ref{tab:placement_main}\\
\tin Earlier random additions & separate Latin hypercubes & 3\,$\times$\,6,000 & unpaired comparison & Section~\ref{sec:results_placement}\\[2pt]
\tabgroup{5}{Calibration and final tests}
\tin Calibration samples for $N_{\rm c}$ & Latin hypercube & 6\,$\times$\,3,000 & entropy threshold for direct recalculation & Section~\ref{sec:results_warm}\\
\tin Calibration sample for complete sets & Latin hypercube & 6,000 & failure ranking and its threshold & Fig.~\ref{fig:decisive_controls}(c)\\
\tin Independent test catalogues & Latin hypercube & 3\,$\times$\,2,500 & final tests only & Tables~\ref{tab:placement_main}, \ref{tab:decisive_controls_main}, \ref{tab:warm_start}\\[2pt]
\tabgroup{5}{Sub-Keplerian flow with a second barotropic pressure term}
\tin Second-pressure catalogue & Latin hypercube & 8,000 & 6,000 training, 2,000 holdout & Section~\ref{sec:results_pressure}\\
\tin Parameter-space maps & three $120\times120$ grids & 43,200 & direct and predicted $N_{\rm c}$ & Fig.~\ref{fig:two_pressure}\\
\bottomrule
\end{tabular}
\par\smallskip\begin{minipage}{\textwidth}\footnotesize
$^{a}$One pool gives the released training addition. Five further pools give the paired random and uncertainty-guided comparisons. Only selected candidates are solved directly.
\end{minipage}
\end{table*}

\subsection{Direct root finding and numerical convergence}
\label{sec:methods_direct}
For every model the direct calculation returns the number $N_{\rm c}$ of admissible critical points, their ordered radii $r_{{\rm c},1}<\dots<r_{{\rm c},N_{\rm c}}$ and their characters. The candidate radii are the roots of $\calE_{\rm c}(r)-\calE=0$. We first divide the radial domain into continuous intervals by removing the horizon, the zeros of $D_{\rm K}$ and the radii where $\partial_r\PhiK$ changes sign. The search begins at $r_++10^{-3}$, and each interval boundary is excluded by
\begin{equation}
 \epsilon_{\rm int}=\max\!\left[2\times10^{-10}\max(|r_{\rm lo}|,|r_{\rm hi}|,1),10^{-10}\right],
 \label{eq:interval_exclusion}
\end{equation}
where $r_{\rm lo}$ and $r_{\rm hi}$ are the ends of the interval. Each interval is sampled with at least 180 points, geometrically spaced when $r_{\rm hi}/r_{\rm lo}>1.15$, with a nominal total of 3,600 points. Every sign change of $\calE_{\rm c}-\calE$ is refined with Brent's method to tolerances of $10^{-11}$. A double root touches zero without a sign change, and a closely spaced pair can escape a coarse grid, so we also refine local minima of $|\calE_{\rm c}-\calE|$ and keep those whose residual falls below $5\times10^{-8}$ of the energy scale. Roots with $|\ln(r_i/r_j)|\leq2\times10^{-6}$ are treated as one radius. On average a model costs 3,619 evaluations of $\calE_{\rm c}(r)$. The calculation never truncates the list of roots, and no model in any sample has more than three. This is a numerical finding for the sampled domain, not an analytical upper bound.

To check that the families are not produced by the radial grid, we repeat the calculation for 1,200 random models and for 85 demanding ones. The 85 form three groups. The first contains the 45 models whose Bernoulli parameter lies closest to a local extremum of $\calE_{\rm c}(r)$, measured by the offset $\delta_{\mathcal E}$ in $\log_{10}\calE$ from the extremum values, where $r_b$ runs over the radii of the extrema,
\begin{equation}
 \delta_{\mathcal E}=\min_b\left|\log_{10}\calE-
 \log_{10}\calE_{\rm c}(r_b)\right|,
 \qquad
 \left.\frac{\dd\calE_{\rm c}}{\dd r}\right|_{r_b}=0.
 \label{eq:fold_offset}
\end{equation}
The others are the 20 models whose innermost critical point lies closest to the horizon and the 20 with the largest outer critical radii. Increasing the resolution from 3,600 to 6,000 points or extending the outer boundary from $10^6$ to $10^7\,GM/c^2$ leaves $N_{\rm c}$ unchanged in all 1,285 models, and Table~\ref{tab:convergence_main} shows that the radii move by less than $5.3\times10^{-8}$ fractionally.

\begin{table*}[!t]
\centering
\caption{Numerical convergence of the direct critical-point calculation. The 1,200 random models are drawn from the full survey. The 85 demanding models are the 45 whose Bernoulli parameter lies closest to an extremum of $\calE_{\rm c}(r)$ (Eq.~\ref{eq:fold_offset}), the 20 whose innermost critical point lies closest to the horizon and the 20 with the largest outer critical radius. The radius shifts are fractional and refer to matched critical points of the demanding models.}
\label{tab:convergence_main}
\small\setlength{\tabcolsep}{4pt}
\begin{tabular}{L{4.8cm} c c c c}
\toprule
 & \multicolumn{1}{c}{1,200 random models} & \multicolumn{3}{c}{85 demanding models}\\
\cline{2-2}\cline{3-5}
Change in the direct calculation & \tch{Models with\\changed $N_{\rm c}$} & \tch{Models with\\changed $N_{\rm c}$} & \tch{Median\\$|\Delta r_{\rm c}|/r_{\rm c}$} & \tch{Maximum\\$|\Delta r_{\rm c}|/r_{\rm c}$}\\
\midrule
Radial sampling raised from 3,600 to 6,000 points & 0 & 0 & 2.89\,$\times$\,10$^{-12}$ & 4.90\,$\times$\,10$^{-8}$\\
Outer boundary moved from $10^{6}$ to $10^{7}\,GM/c^2$ & 0 & 0 & 2.42\,$\times$\,10$^{-12}$ & 5.28\,$\times$\,10$^{-8}$\\
\bottomrule
\end{tabular}
\end{table*}

\subsection{Classical tabulation of the critical-energy curve}
\label{sec:methods_classical}
In the inviscid model the Bernoulli parameter enters the critical-point condition only as the level $\calE$ in $\calE_{\rm c}(r;a_k,\ell,\gamma)=\calE$. The classical energy--angular-momentum analysis of these flows exploits this separability \citep{Chakrabarti1989,Chakrabarti1990}. We turn it into a direct competitor of the learned calculation. The admissible curve $\calE_{\rm c}(r)$ is tabulated once on a regular grid in $(a_k,\ell,\gamma)$, at 2,400 radii in the coordinate $\xi=\ln(r-r_+)$ so that the horizon lies at the same place for every spin. For a query model the roots are located by linear interpolation on each of the eight neighbouring tabulated curves at the query value of $\calE$. The number of critical points is then the weighted majority over the eight grid points, and the radii are the weighted geometric means over the grid points that share it. Interpolating the curves themselves before root finding performs worse, because the edges of the admissible intervals move with the parameters. We use grids of 13,797 and 43,927 grid points, which cost $3.3\times10^7$ and $1.05\times10^8$ evaluations of $\calE_{\rm c}(r)$. The learned calculations below are trained on 19,500 directly calculated models, about $7.1\times10^7$ evaluations, so the two grids span the numerical effort used to generate the training models.

\subsection{Classification and regression with neural networks and tree ensembles}
\label{sec:methods_staged}
The learned calculations take the same four parameters $\vect\theta$ as the direct calculation and are trained on its output. Each parameter is standardised to zero mean and unit variance with the statistics of the training sample. The staged calculation follows the order of the physical problem,
\begin{equation}
 \vect\theta\longrightarrow\widehat N_{\rm c}
 \longrightarrow\left[\widehat r_{{\rm c},j}\right]_{j=1}^{\widehat N_{\rm c}},
 \label{eq:ml_sequence}
\end{equation}
where hats denote predicted quantities. For the sampled families the saddle or O-type character then follows from $N_{\rm c}$ and radial order (Section~\ref{sec:character}), so no learned model is needed for them. The signs of the two velocity gradients are not predicted by ML. They can be evaluated from Eq.~(\ref{eq:lhopital}) once a radius has been numerically refined. Table~\ref{tab:models} summarises every learned model, and Appendix~\ref{app:config} gives the settings of the methods used only for comparison.

The first step is a classifier. For each model it returns a probability $p_k$ that $N_{\rm c}=k$, with $k=0$ to 3, and the predicted $\widehat N_{\rm c}$ is the most probable value. Our classifier is a multilayer perceptron (MLP), a feed-forward neural network in which each layer applies a linear transformation followed by a fixed nonlinear function. It has three hidden layers of 96, 96 and 48 hyperbolic-tangent (tanh) units and a four-way softmax output. It is trained by minimising the cross-entropy, the mean of $-\ln p_{N_{\rm c}}$ over the training models, plus a small quadratic penalty on the weights, with the Adam (adaptive moment estimation) optimizer~\citep{KingmaBa2015}, and training stops when the accuracy on a 15 per cent validation part of the training sample no longer improves. To test this choice we compare it with six standard classifiers. They are logistic regression, distance-weighted $k$-nearest neighbours ($k$NN), a support-vector machine with a radial-basis-function kernel (RBF-SVM) \citep{CortesVapnik1995}, random forest \citep{Breiman2001}, extremely randomised trees (Extra Trees) \citep{Geurts2006} and histogram gradient boosting \citep{Friedman2001}. All seven use the same stratified split into 13,500 training models and a 4,500-model reference holdout, with the standardisation fitted on the training part only. Because the MLP is chosen by its holdout performance, the three independent catalogues provide the unbiased test.

The second step uses one regressor for each family $N_{\rm c}=1$, 2 and 3, trained only on models of that family, so that the outer radius of a two-point model and that of a three-point model are never mixed. We use two kinds. The first is a set of Extra-Trees regressors, one for each ordered position $j$ in each family, each averaging 500 randomised regression trees that predict $\log_{10}r_{{\rm c},j}$. The second is a neural family regressor, a feed-forward network with three hidden layers of 256 sigmoid-weighted linear units (SiLU) \citep{Elfwing2018}. It predicts $\log_{10}r_{{\rm c},1}$ and the $N_{\rm c}-1$ gaps $\log_{10}r_{{\rm c},j+1}-\log_{10}r_{{\rm c},j}$, which are kept positive by the softplus function $\ln(1+{\rm e}^z)$. The predicted radii are therefore ordered by construction, and two radii join when their gap tends to zero. It is trained for 300 epochs, that is 300 passes through the training models, by minimising the mean absolute error in $\log_{10}r_{\rm c}$ with the AdamW optimiser, a form of Adam with decoupled weight decay \citep{LoshchilovHutter2019}. Both staged calculations use the same released classifier, which is the MLP retrained after the first application of the uncertainty-based selection of Section~\ref{sec:methods_addition}. Its error rate of 0.51 per cent on the reference holdout is slightly larger than in the five later repetitions of that selection. All learned calculations of the complete set are trained on the same 19,500 models, the 13,500 original training models together with those 6,000 selected models.

The comparison is a single network that always predicts $N_{\rm c}$, three radii and three dynamical characters, with the outputs beyond $N_{\rm c}$ ignored in training and testing. Its training loss is the sum of a cross-entropy for $N_{\rm c}$, a weighted error in $\log_{10}r_{\rm c}$ over the radii that exist and a weighted cross-entropy for the characters. We train two sizes for five seeds each. The small network has the 96--96--48 tanh layers of the classifier. The large network has the three hidden layers of 256 SiLU units and the ordered radius outputs of the neural family regressor, 300 epochs of training, and a radius-loss weight chosen on a training-only validation split. A version of the large network with three independent radius outputs gives the same result to within its scatter (Appendix~\ref{app:config}), so the ordering of the outputs is not what matters. All settings were fixed with training-only development runs.

\begin{table*}[!t]
\centering
\caption{Learned models used in this paper. Every model takes the four standardised parameters $\vect\theta=(a_k,\ell,\log_{10}\calE,\gamma)$ as input and, unless stated otherwise, is trained on the 19,500 directly calculated models of Section~\ref{sec:methods_addition}. The classifier comparison of Table~\ref{tab:classifiers_main} uses the 13,500 original training models. Here $\eta_0$ is the initial learning rate, MAE the mean absolute error, the Huber term an absolute error smoothed near zero, and $w_r$ and $w_t$ the weights of the radius and character terms in the loss. Early stopping and the best epoch are judged on a 15 per cent validation part of the training sample.}
\label{tab:models}
\small\setlength{\tabcolsep}{4pt}
\begin{tabular}{@{}L{3.2cm} L{3.0cm} L{2.4cm} L{3.8cm} L{3.5cm}@{}}
\toprule
Model & Output & Architecture & Training loss & Optimisation\\
\midrule
\tabgroup{5}{Staged calculation, step 1}
\tin Classifier for $N_{\rm c}$ (MLP) & $p_k$ for $N_{\rm c}=0$--3 & 96--96--48 tanh units & cross-entropy, $L_2$ penalty $2\times10^{-5}$ & Adam, $\eta_0=1.5\times10^{-3}$, early stopping\\
\tabgroup{5}{Staged calculation, step 2, one regressor per family}
\tin Extra-Trees family regressors & $\log_{10}r_{{\rm c},j}$ for each position $j$ & 500 trees, leaf size 2 & squared error in $\log_{10}r_{\rm c}$ & random split thresholds, no bootstrap\\
\tin Neural family regressors & $\log_{10}r_{{\rm c},1}$ and $N_{\rm c}-1$ positive gaps & 256--256--256 SiLU units & MAE in $\log_{10}r_{\rm c}$ & AdamW, $\eta_0=2\times10^{-3}$, 300 epochs\\
\tabgroup{5}{Single network with a fixed number of outputs, for comparison}
\tin Small single network & $p_k$, three radii, three characters & 96--96--48 tanh units & class-balanced cross-entropy, Huber radius term, $w_r=1$, $w_t=0.5$ & Adam, $\eta_0=1.5\times10^{-3}$, best epoch\\
\tin Large single network & $p_k$, $\log_{10}r_{{\rm c},1}$, two gaps, characters & 256--256--256 SiLU units & class-balanced cross-entropy, radius MAE, $w_r=8$, $w_t=0.5$ & AdamW, $\eta_0=2\times10^{-3}$, 300 epochs, best epoch\\
\bottomrule
\end{tabular}
\end{table*}

\subsection{Uncertainty-guided selection of new training models}
\label{sec:methods_addition}
A limited number of new direct calculations can be placed anywhere in parameter space. The MLP first evaluates an independent 80,000-model Latin-hypercube sample, and for each model we compute the entropy of the predicted probabilities,
\begin{equation}
 H=-\sum_{k=0}^{3}p_k\ln p_k,
 \label{eq:entropy}
\end{equation}
which is zero when the prediction is certain and largest when the probability is shared between several values of $N_{\rm c}$. This is uncertainty sampling \citep{Settles2009}. We select the 4,000 models with the largest $H$ and draw another 2,000 with probability weighted towards large $H$. They are solved directly and added to the training set, and the MLP is retrained. Five repetitions use different candidate samples, selections, initialisations and calibration samples, with the original training set and holdout fixed. For each of these five candidate samples we also draw 6,000 models uniformly at random from the same sample, solve them directly, add them to the same training set and train an MLP with the same initialisation. Each pair of networks therefore differs only in where the new direct calculations were placed. Both members of every pair are tested on the reference holdout and on the three independent catalogues of Section~\ref{sec:methods_reliability}, which were not used to choose the classifier. An earlier, unpaired comparison added three random sets of 6,000 models drawn from separate Latin hypercubes.

\subsection{Rejection of uncertain predictions and warm-started root finding}
\label{sec:methods_reliability}
Three further 2,500-model catalogues are generated independently, solved directly and used only for the final tests. A learned prediction is useful only if the cases that still need the direct calculation can be identified. When only $N_{\rm c}$ is required we use the entropy $H$, with a threshold fixed on a separate 3,000-model calibration sample at 95 per cent coverage. When no error occurs among the accepted models we quote the one-sided exact binomial upper limit on the error probability as a working binomial estimate. The Latin-hypercube design does not supply independent Bernoulli trials, so this is not a distribution-free guarantee \citep{Geifman2017}. When the complete set is required, uncertainty in $N_{\rm c}$ is not enough, because a correct number can still come with misplaced radii. For the staged calculation with Extra-Trees radii we therefore rank the learned sets by their chance of being wrong, using $p_k$, the spread of the radius predictions among the trees, the predicted separation of neighbouring radii and the predicted $N_{\rm c}$. The ranking is learned on one half of a 6,000-model calibration sample and the threshold is fixed on the other half.

The learned set can also start the direct solver. We test this with the staged calculation with Extra-Trees radii, the less accurate of the two staged variants. For each accepted model each predicted radius is refined by Brent's method, starting from a bracket of $\pm5$ per cent that is doubled until it contains a sign change of $\calE_{\rm c}-\calE$, without leaving the admissible interval of the direct calculation that contains the predicted radius. Models above the entropy threshold, or whose refinement fails, are passed to the full direct search. The cost is counted in evaluations of $\calE_{\rm c}(r)$, which is a measure of numerical root-search work for this model. Each refined set is compared root by root with the direct calculation and counted as agreeing with the reference when the number is correct and every radius agrees to a fractional $10^{-7}$, close to the convergence of the direct calculation itself (Table~\ref{tab:convergence_main}). Refinement cannot recover a critical point that the classifier has missed. Predictions of zero roots also receive no numerical refinement. The completeness of an accepted set therefore rests on its predicted $N_{\rm c}$ and is assessed empirically against the direct calculation.

\subsection{Performance metrics and timing}
\label{sec:methods_metrics}
The accuracy is the fraction of models for which $N_{\rm c}$ is correct. Because the families occur with different frequencies we also quote the balanced accuracy, the mean over the four families of the fraction correctly predicted, and the macro-averaged $F_1$ score, the mean over the families of the harmonic mean of precision and recall. The fractional radius error is $\epsilon_r=|\widehat r_{\rm c}-r_{\rm c}|/r_{\rm c}$. The log loss, $-\langle\ln p_{N_{\rm c}}\rangle$, where $p_{N_{\rm c}}$ is the predicted probability of the true $N_{\rm c}$ and the average is over models, measures the quality of the probabilities \citep{Guo2017}, which decide where new direct calculations go and when the direct calculation is used. A complete set is correct only when $N_{\rm c}$ is correct, every ordered radius lies within a stated tolerance of the direct value, the radii are correctly ordered and every dynamical character (saddle or O-type) is correct. The separate velocity-gradient labels are not part of this metric. A fast direct count, which evaluates $\calE_{\rm c}-\calE$ on a fixed grid of 3,600 inner and 1,800 outer points and counts sign changes and near-touching roots without refining them, gives a further comparison when only $N_{\rm c}$ is needed \citep{Lam2015}. Timings use five logical central processing units (CPUs) of an AMD EPYC~9V74 processor with one thread per core under Python~3.13. They compare the implementations used here and are not hardware-independent.

\section{Results}
\label{sec:results}

\subsection{Census of critical points in the direct catalogue}
\label{sec:results_census}
Of the 18,000 sub-Keplerian models, 3,632 contain no admissible critical point, 8,713 contain one, 3,558 contain two and 2,097 contain three. The 22,120 critical points are classified in Table~\ref{tab:character_counts}. There are 12,456 X-type, 4,009 N-type and 5,655 O-type points according to the velocity gradients. The eigenvalues show that the 4,009 points with same-sign velocity gradients are also saddles. The resulting totals are 16,465 saddles and 5,655 spiral-type (O-type) points. The closest critical point lies $0.0657\,GM/c^2$ outside the horizon, the smallest value of $D_{\rm K}$ is 0.0274 and the largest sonic speed is given by $v_{\rm c}^2=c_{{\rm s},\rm c}^2=0.2562$. The dynamical characters follow the ordering of Section~\ref{sec:character} without exception in the sampled families. Every one-point model has a saddle, every two-point model an O-type point inside a saddle, and every three-point model the sequence saddle, O-type, saddle. The same holds in the independent and calibration catalogues.

\begin{table}[!t]
\centering
\caption{Classification of the 22,120 critical points in the single-polytrope catalogue. The slope count uses the two radial velocity gradients. The eigenvalue count gives the dynamical types. The 4,009 points with same-sign slopes have real eigenvalues of opposite signs. The O-type points have purely imaginary eigenvalues.}
\label{tab:character_counts}
\small\setlength{\tabcolsep}{4pt}
\begin{tabular}{@{}lrr@{}}
\toprule
Type & Slope count & Eigenvalue count\\
\midrule
Saddle (X-type) & 12,456 & 16,465\\
Nodal (N-type) & 4,009 & 0\\
Spiral (O-type) & 5,655 & 5,655\\
\midrule
Total & 22,120 & 22,120\\
\bottomrule
\end{tabular}
\end{table}

\subsection{Classification of the number of critical points}
\label{sec:results_nc}
\begin{figure*}[!t]
\centering
\includegraphics[width=0.90\textwidth]{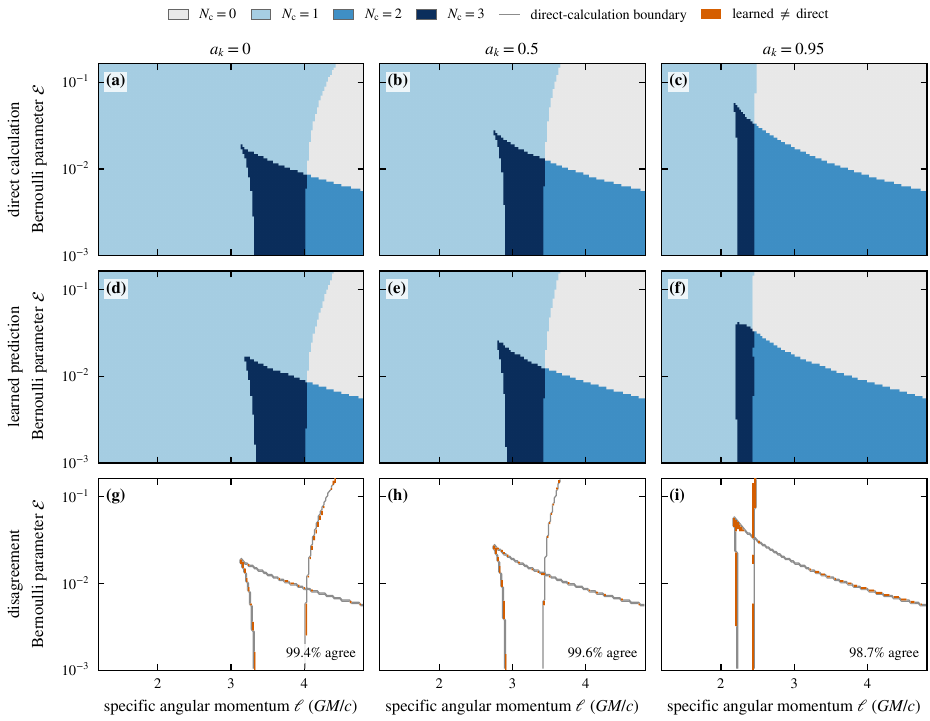}
\caption{Number of admissible critical points $N_{\rm c}$ across the sub-Keplerian parameter space at $\gamma=4/3$, for $a_k=0$, 0.5 and 0.95. Panels (a)--(c) show the direct calculation and panels (d)--(f) the MLP prediction on the same $140\times140$ grid. Panels (g)--(i) mark the disagreements on top of the boundaries between families from the direct calculation and quote the agreement within the displayed window. The figure shows $1.2\leq\ell\leq4.8$ and $10^{-3}\leq\calE\leq10^{-0.8}$, while the grids and the training sample extend to $\calE=10^{-4.5}$.}
\label{fig:nc_maps}
\end{figure*}

Table~\ref{tab:classifiers_main} compares the classifiers on the reference holdout. The MLP recovers $N_{\rm c}$ for 98.98 per cent of the models, with the best probabilities, and its five-fold cross-validated accuracy is $98.90\pm0.16$ per cent. Logistic regression reaches only 87.80 per cent, because the boundaries between families are strongly curved in parameter space. For four of the seven classifiers, including the MLP, the recall is lowest for the three-point family, which occupies the narrowest band in parameter space (Fig.~\ref{fig:nc_maps}). The support-vector machine reaches the highest recall for this family, 99.05 per cent, but assigns the wrong $N_{\rm c}$ to 4.4 per cent of the one-point models.

\begin{table*}[!t]
\centering
\caption{Prediction of the number of admissible critical points, $N_{\rm c}$, before any additional direct calculations are made. Every classifier uses the same split into 13,500 training models and a 4,500-model reference holdout, which contains 908, 2,178, 890 and 524 models with zero to three critical points. The recall of a family is the percentage of its models that are assigned the correct $N_{\rm c}$, and the balanced accuracy is the mean of the four recalls. Smaller log loss means better probabilities. Bold marks the best value in each column.}
\label{tab:classifiers_main}
\small\setlength{\tabcolsep}{4pt}
\begin{tabular}{l c c c c c c c c}
\toprule
 & & & & & \multicolumn{4}{c}{Recall by family (\%)}\\
\cline{6-9}
Classifier & \tch{Accuracy\\(\%)} & \tch{Balanced\\accuracy (\%)} & \tch{Macro\\$F_1$ (\%)} & Log loss & $N_{\rm c}=0$ & $N_{\rm c}=1$ & $N_{\rm c}=2$ & $N_{\rm c}=3$\\
\midrule
Multilayer perceptron (MLP) & \best{98.98} & \best{98.72} & \best{98.71} & \best{0.0242} & 98.79 & \best{99.49} & \best{98.31} & 98.28\\
Histogram gradient boosting & 97.31 & 96.78 & 96.57 & 0.0674 & 97.69 & 97.80 & 97.75 & 93.89\\
Support-vector machine (RBF) & 97.22 & 97.99 & 96.58 & 0.0400 & \best{99.23} & 95.59 & 98.09 & \best{99.05}\\
Random forest & 96.82 & 96.40 & 95.95 & 0.1039 & 97.47 & 97.15 & 97.08 & 93.89\\
Extra Trees & 96.42 & 96.80 & 95.53 & 0.1430 & 98.46 & 95.45 & 96.52 & 96.76\\
$k$-nearest neighbours & 95.09 & 93.51 & 93.51 & 0.1470 & 95.93 & 96.83 & 95.39 & 85.88\\
Logistic regression & 87.80 & 89.27 & 86.06 & 0.3162 & 95.70 & 82.97 & 92.92 & 85.50\\
\bottomrule
\end{tabular}
\end{table*}

Fig.~\ref{fig:nc_maps} shows where each family occurs. At small $\ell$ there is a single critical point. Increasing $\ell$ strengthens centrifugal support and opens a band with three critical points. At still larger $\ell$ the flow has two critical points at small $\calE$ and none at large $\calE$. Increasing the prograde spin moves the three-point band to smaller $\ell$, narrows it in $\ell$ and raises its upper edge in $\calE$. The MLP agrees with the direct calculation at 99.21 per cent of the displayed points and 99.05 per cent over the full grids. Its disagreements lie on the boundaries between families, where two critical radii are about to join or a critical point is about to cross an admissibility boundary. There a small change in the flow parameters changes $N_{\rm c}$, so a classifier trained on a finite sample can place the boundary only to within the local sampling density. Withholding an entire band of $\ell$ or $\log_{10}\calE$ from training lowers the accuracy inside it to 97.4 and 97.9 per cent, while withholding a band of spin or adiabatic index leaves it above 99.2 per cent (Appendix~\ref{app:config}). The angular momentum and the Bernoulli parameter move the boundaries most directly, as Fig.~\ref{fig:critical_curves} leads one to expect.

\subsection{Uncertainty-guided versus random training models}
\label{sec:results_placement}
\begin{figure*}[!t]
\centering
\includegraphics[width=\textwidth]{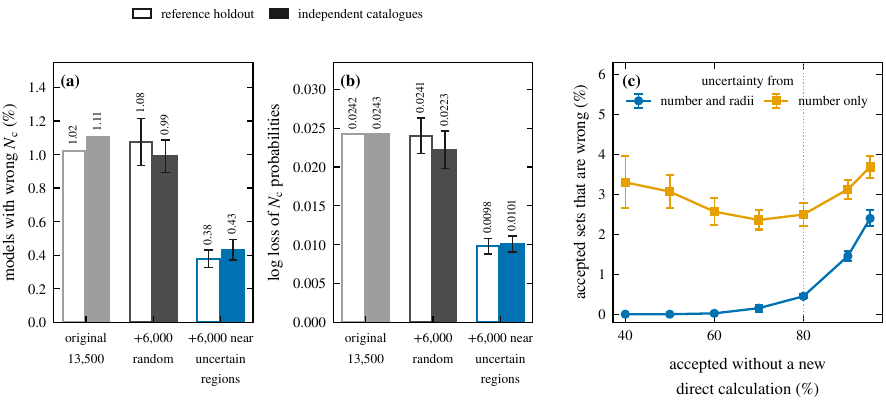}
\caption{Panel (a) shows the percentage of models with the wrong $N_{\rm c}$ for the original 13,500-model training sample and after adding 6,000 directly calculated models drawn at random or near uncertain regions from the same candidate samples. Open bars show the reference holdout and filled bars the mean of the three independent catalogues. Panel (b) shows the corresponding log loss. Panel (c) shows, for the staged calculation with Extra-Trees radii on the independent catalogues, the percentage of accepted complete sets that are wrong against the fraction accepted without a new direct calculation, for a reliability estimate built from the number and radius predictions and for one based only on uncertainty in $N_{\rm c}$. Error bars are sample standard deviations and are shown only where repeated runs or catalogues exist.}
\label{fig:decisive_controls}
\end{figure*}

The boundaries in Fig.~\ref{fig:nc_maps} are where the predicted probabilities are shared between neighbouring values of $N_{\rm c}$, so the entropy $H$ is large there. Table~\ref{tab:placement_main} and Fig.~\ref{fig:decisive_controls}(a,b) compare the two ways of adding 6,000 directly calculated models. On the three independent catalogues, which played no part in choosing the classifier, the error rate falls from 1.11 per cent for the original sample to $0.43\pm0.06$ per cent when the new models are placed near uncertain regions, but only to $0.99\pm0.10$ per cent when they are drawn at random from the same candidates. Guided placement is better in all five pairs, by $0.56\pm0.14$ percentage points on the independent catalogues and $0.70\pm0.18$ on the reference holdout, and it lowers the log loss on the independent catalogues from 0.0243 to $0.0101\pm0.0010$, against $0.0223\pm0.0024$. On the reference holdout the error rate falls from 1.02 to $0.38\pm0.05$ per cent with guided placement. The earlier unpaired random additions gave $0.87\pm0.11$ per cent there, slightly below the $1.08\pm0.14$ per cent of the paired random runs but still more than twice the guided value. The improvement comes from where the new calculations are placed. The selected models contain 25.8 per cent three-point models, more than twice the 11.6 per cent of the catalogue, and only 33.8 per cent one-point models, against 48.4 per cent. Random models instead follow the catalogue and fall mostly inside wide families that are already predicted correctly.

\begin{table*}[!t]
\centering
\caption{Paired test of where 6,000 additional directly calculated models are placed. For each of five seeds the random and uncertainty-guided models are drawn from the same 80,000-model candidate sample and trained with the same network initialisation. The first row uses only the original 13,500-model training sample. The composition columns give the percentage of added models in each family, and for comparison the main catalogue contains 20.2, 48.4, 19.8 and 11.6 per cent. Results are given for the 4,500-model reference holdout (Ref.) and the three independent catalogues (Ind.), which were not used to choose the classifier. Uncertainties are sample standard deviations over the five seeds, the last row gives the mean paired difference, and bold marks the best value in each column.}
\label{tab:placement_main}
\small\setlength{\tabcolsep}{3pt}
\begin{tabular}{L{3.25cm} c c c c c c c c}
\toprule
 & \multicolumn{4}{c}{Composition of added models (\%)} & \multicolumn{2}{c}{Wrong $N_{\rm c}$ (\%)} & \multicolumn{2}{c}{Log loss}\\
\cline{2-5}\cline{6-7}\cline{8-9}
Training sample & $N_{\rm c}=0$ & $N_{\rm c}=1$ & $N_{\rm c}=2$ & $N_{\rm c}=3$ & Ref. & Ind. & Ref. & Ind.\\
\midrule
Original sample only & -- & -- & -- & -- & 1.02 & 1.11 & 0.0242 & 0.0243\\
Plus 6,000 random models & 19.7 & 48.7 & 19.8 & 11.8 & 1.08\,$\pm$\,0.14 & 0.99\,$\pm$\,0.10 & 0.0241\,$\pm$\,0.0023 & 0.0223\,$\pm$\,0.0024\\
Plus 6,000 uncertainty-selected models & 18.7 & 33.8 & 21.8 & 25.8 & \best{0.38\,$\pm$\,0.05} & \best{0.43\,$\pm$\,0.06} & \best{0.0098\,$\pm$\,0.0010} & \best{0.0101\,$\pm$\,0.0010}\\
\midrule
Paired difference (random minus guided) & & & & & 0.70\,$\pm$\,0.18 & 0.56\,$\pm$\,0.14 & 0.0142\,$\pm$\,0.0023 & 0.0122\,$\pm$\,0.0029\\
\bottomrule
\end{tabular}
\end{table*}

\subsection{Accuracy of the predicted critical radii}
\label{sec:results_radii}
\begin{figure}[!t]
\centering
\includegraphics[width=\columnwidth]{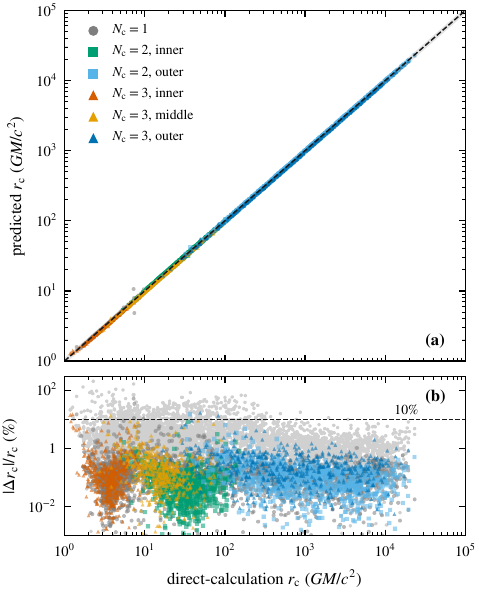}
\caption{Ordered critical radii predicted by the neural family regressors when the true $N_{\rm c}$ is supplied, for the reference holdout. Panel (a) compares predicted and directly calculated radii, with colours and symbols separating the ordered points of each family. Panel (b) shows the fractional error, with the Extra-Trees errors of the original-sample regressors in grey and the dashed line at 10 per cent.}
\label{fig:radius_parity}
\end{figure}

Among standard regressors trained on the original sample with the true $N_{\rm c}$ supplied, Extra Trees gives the smallest median and 90th-percentile fractional errors, 1.49 and 8.26 per cent (Appendix~\ref{app:config}). Trained on the enlarged 19,500-model sample, Extra Trees give 1.22 and 6.50 per cent, and the neural family regressor trained on the same sample gives 0.10 and 0.48 per cent. Fig.~\ref{fig:radius_parity} shows its predictions from $r_{\rm c}\sim GM/c^2$ to beyond $10^4\,GM/c^2$, with the Extra-Trees errors in grey for comparison. Only 0.2 per cent of its radii lie more than 10 per cent from the direct values. The largest errors occur for the middle and outer points of three-point models, with medians of 0.15 and 0.23 per cent. This follows from Eq.~(\ref{eq:critical_energy}). The sensitivity of a critical radius to the Bernoulli parameter is $\dd r_{\rm c}/\dd\calE=(\dd\calE_{\rm c}/\dd r)^{-1}$, which diverges at the extrema of $\calE_{\rm c}(r)$ where neighbouring radii join, and these points lie next to such extrema.

\subsection{Recovery of the complete critical-point set}
\label{sec:results_staged}
Table~\ref{tab:decisive_controls_main} compares six calculations of the complete set at a 10 per cent radius tolerance. The staged calculation with neural family regressors recovers it for $99.30\pm0.02$ per cent of the reference holdout and $99.34\pm0.02$ per cent of the independent catalogues. Most of its failures are errors in $N_{\rm c}$. Given the correct number it places every radius within 10 per cent for 99.8 per cent of models in the reference holdout and 99.7 per cent in the independent catalogues (middle columns of Table~\ref{tab:decisive_controls_main}). By family the success rates on the independent catalogues are 99.81, 99.41, 99.31 and 98.30 per cent for zero to three critical points, and at a tolerance of 1 per cent the complete set is still recovered for 96.0 per cent of models.

On the independent catalogues the large single network predicts $N_{\rm c}$ slightly better, at $99.81\pm0.05$ per cent, but recovers the complete set for only $97.59\pm0.49$ per cent. Given the correct number it places every radius within 10 per cent for 97.7 per cent of models, so it makes nine to twelve times as many radius failures as the family regressors on the independent and reference samples. The small single network, with 96--96--48 layers, recovers only $49.97\pm2.94$ per cent on the independent catalogues despite a 99.17 per cent accuracy for $N_{\rm c}$. A single network can therefore represent the changing set if it is large and well trained, but it then has to learn several different relations between the parameters and the radius in each output. For instance, the first radius output is the single saddle of a one-point model, the inner spiral-type point of a two-point model and the inner saddle of a three-point model. Training one regressor per family removes this burden and leaves each regressor one smooth relation to learn.

The classical tabulation reaches 96.56 and 97.62 per cent on the reference holdout for the two grids, and $96.47\pm0.62$ and $97.87\pm0.30$ per cent on the independent catalogues. About half of its failures are wrong values of $N_{\rm c}$ and half are radii more than 10 per cent from the direct values, and both shrink as the grid is refined. At a comparable number of direct function evaluations it is less accurate than the staged calculation, and it needs about 50 per cent more function evaluations to match the large single network. It also depends on the separability of $\calE$, which is special to the inviscid model.

\begin{table*}[!t]
\centering
\caption{Recovery of the complete critical-point set at a 10 per cent radius tolerance by six calculations, on the 4,500-model reference holdout (Ref.) and the three independent catalogues (Ind.). The second column gives the number of evaluations of $\calE_{\rm c}(r)$ used to build each calculation, and the learned calculations are trained on 19,500 directly calculated models. The middle pair of columns gives the percentage of models with the correct $N_{\rm c}$ whose radii all lie within 10 per cent, and is the ratio of the outer pairs. Uncertainties are standard deviations over five training seeds for the networks and the neural family regressors, and over the three independent catalogues otherwise. Both staged rows use one released classifier, so their scatter excludes retraining of the classifier. The reliability tests and warm starts need a further 9,000 calibration models, about $3.3\times10^{7}$ evaluations, which are not included in this column. Bold marks the best value in each column.}
\label{tab:decisive_controls_main}
\small\setlength{\tabcolsep}{2pt}
\begin{tabular}{L{3.15cm} c c c c c c c}
\toprule
 & & \multicolumn{2}{c}{Correct $N_{\rm c}$ (\%)} & \multicolumn{2}{c}{Correct radii given $N_{\rm c}$ (\%)} & \multicolumn{2}{c}{Complete set correct (\%)}\\
\cline{3-4}\cline{5-6}\cline{7-8}
Calculation & \tch{Function\\evaluations} & Ref. & Ind. & Ref. & Ind. & Ref. & Ind.\\
\midrule
\tabgroup{8}{Tabulated critical-energy curve, no learning}
\tin Coarse (13,797 grid points) & 3.3\,$\times$\,10$^{7}$ & 98.27 & 98.32\,$\pm$\,0.17 & 98.26 & 98.11 & 96.56 & 96.47\,$\pm$\,0.62\\
\tin Fine (43,927 grid points) & 1.05\,$\times$\,10$^{8}$ & 98.56 & 98.85\,$\pm$\,0.09 & 99.05 & 99.00 & 97.62 & 97.87\,$\pm$\,0.30\\
\tabgroup{8}{Single network with a fixed number of outputs}
\tin Small (96--96--48) & 7.1\,$\times$\,10$^{7}$ & 99.26\,$\pm$\,0.20 & 99.17\,$\pm$\,0.25 & 50.11\,$\pm$\,3.14 & 50.39\,$\pm$\,2.86 & 49.75\,$\pm$\,3.17 & 49.97\,$\pm$\,2.94\\
\tin Large ($3\times256$) & 7.1\,$\times$\,10$^{7}$ & \best{99.87\,$\pm$\,0.04} & \best{99.81\,$\pm$\,0.05} & 97.73\,$\pm$\,0.59 & 97.78\,$\pm$\,0.61 & 97.60\,$\pm$\,0.61 & 97.59\,$\pm$\,0.49\\
\tabgroup{8}{Staged calculation, classifier followed by one regressor per family}
\tin Extra-Trees radii & 7.1\,$\times$\,10$^{7}$ & 99.49 & 99.60\,$\pm$\,0.08 & 95.06 & 95.11 & 94.58 & 94.73\,$\pm$\,0.43\\
\tin Neural family radii & 7.1\,$\times$\,10$^{7}$ & 99.49 & 99.60\,$\pm$\,0.08 & \best{99.81\,$\pm$\,0.02} & \best{99.74\,$\pm$\,0.10} & \best{99.30\,$\pm$\,0.02} & \best{99.34\,$\pm$\,0.02}\\
\bottomrule
\end{tabular}
\end{table*}

\begin{table*}[!t]
\centering
\caption{Warm-started refinement of the learned critical-point sets from the staged calculation with Extra-Trees radii. Models whose classifier entropy is above the threshold, and models whose bracket search finds no sign change, are passed to the full direct search. Accepted models predicted to have no critical point need no evaluation, and every other accepted model is refined from its learned radii. A set agrees with the reference when it has the direct $N_{\rm c}$ and every radius lies within a fractional $10^{-7}$ of the direct value. Costs are numbers of evaluations of $\calE_{\rm c}(r)$. The full direct search needs 3,619 per model in every sample, and the saving factor is the ratio of this cost to the mean cost per model of the warm-started calculation, including the models sent to the direct search. The savings exclude the one-off cost of the training and calibration samples.}
\label{tab:warm_start}
\small\setlength{\tabcolsep}{4pt}
\begin{tabular}{@{}l r c c c c c c c c c@{}}
\toprule
 & & \multicolumn{2}{c}{To direct search} & \multicolumn{2}{c}{From learned set} & \multicolumn{2}{c}{Agreement} & \multicolumn{3}{c}{Evaluations of $\calE_{\rm c}(r)$}\\
\cline{3-4}\cline{5-6}\cline{7-8}\cline{9-11}
Sample & Models & \tch{Above\\threshold} & \tch{No\\bracket} & \tch{$N_{\rm c}=0$} & Refined & \tch{Agreed\\sets (\%)} & \tch{Largest\\$|\Delta r_{\rm c}|/r_{\rm c}$} & \tch{Median per\\refined model} & \tch{Mean per\\model} & \tch{Saving\\factor}\\
\midrule
Reference holdout & 4,500 & 220 & 17 & 866 & 3,397 & 100 & 5.8\,$\times$\,10$^{-8}$ & 11 & 202 & 17.9\\[2pt]
\tabgroup{11}{Independent catalogues}
\tin Catalogue 1 & 2,500 & 105 & 7 & 478 & 1,910 & 100 & 5.9\,$\times$\,10$^{-8}$ & 10 & 174 & 20.8\\
\tin Catalogue 2 & 2,500 & 109 & 11 & 472 & 1,908 & 100 & 5.8\,$\times$\,10$^{-8}$ & 10 & 185 & 19.5\\
\tin Catalogue 3 & 2,500 & 110 & 10 & 494 & 1,886 & 100 & 5.8\,$\times$\,10$^{-8}$ & 10 & 185 & 19.5\\
\midrule
\tin All three combined & 7,500 & 324 & 28 & 1,444 & 5,704 & 100 & 5.9\,$\times$\,10$^{-8}$ & 10 & 182 & 19.9\\
\bottomrule
\end{tabular}
\end{table*}
\subsection{Rejection thresholds and warm-started refinement}
\label{sec:results_warm}
When only $N_{\rm c}$ is needed, the entropy threshold accepts 4,280 of the 4,500 reference models with no error in the accepted values. Zero errors in 4,280 models give, under a binomial model, a one-sided 95 per cent upper limit on the error probability of $7.0\times10^{-4}$, inside the sampled range. When the complete set is needed, uncertainty in $N_{\rm c}$ is a poor guide. Fig.~\ref{fig:decisive_controls}(c) shows that, at an accepted fraction near 80 per cent, the estimate built from the number and radius predictions leaves $0.45\pm0.05$ per cent of accepted Extra-Trees sets wrong in the independent catalogues, against $2.49\pm0.29$ per cent for uncertainty in $N_{\rm c}$ alone.

On the tested samples the warm start removes the remaining radius errors (Table~\ref{tab:warm_start}). In the reference holdout 220 models are above the entropy threshold and are solved directly. Of the 4,280 accepted models, 866 are predicted to have no critical point and need no work, 3,397 are refined from their learned radii, and 17 whose bracket search fails are passed to the direct search. Every resulting set agrees with the direct calculation, with a largest fractional deviation of $5.8\times10^{-8}$. A refined model with at least one critical point needs a median of 11 and a mean of 15 evaluations of $\calE_{\rm c}(r)$, against 3,619 for the full direct search. Including the models solved directly, the mixed calculation costs 202 evaluations per model, 18 times fewer. The three independent catalogues give the same result, with 7,148 accepted models handled from their learned sets, 28 refinement failures and 324 rejected models, every final set in agreement with the direct calculation and savings by factors of 19.5 to 20.8. No accepted model in the 12,000 has a wrong $N_{\rm c}$. Using the independent catalogues alone, which played no part in developing the method, zero errors in 7,176 accepted models give, under a binomial model, a one-sided 95 per cent upper limit of $4.2\times10^{-4}$ on the probability that an accepted set misses or adds a critical point. The reference holdout alone gives $7.0\times10^{-4}$ from 4,280 accepted models. These savings apply to each new model once the 19,500 training models and the calibration samples have been calculated, and they do not include that cost.

\subsection{Comparison with a fast grid-based root count}
\label{sec:results_fast}
When only the number of critical points is required, the fast direct calculation is more accurate than the unfiltered MLP. The fast direct count disagrees with the reference in one of the 4,500 holdout models, an accuracy of 99.978 per cent, at a median cost of $74.3\,\mu$s per model, against $808.6\,\mu$s for the full direct calculation and $3.79\,\mu$s for the MLP. For this simplified problem the direct count is therefore an attractive alternative whenever the radii and an estimate of reliability are not needed, especially if training costs matter.

\subsection{Effect of a second barotropic pressure term}
\label{sec:results_pressure}
\begin{figure*}[!t]
\centering
\includegraphics[width=0.90\textwidth]{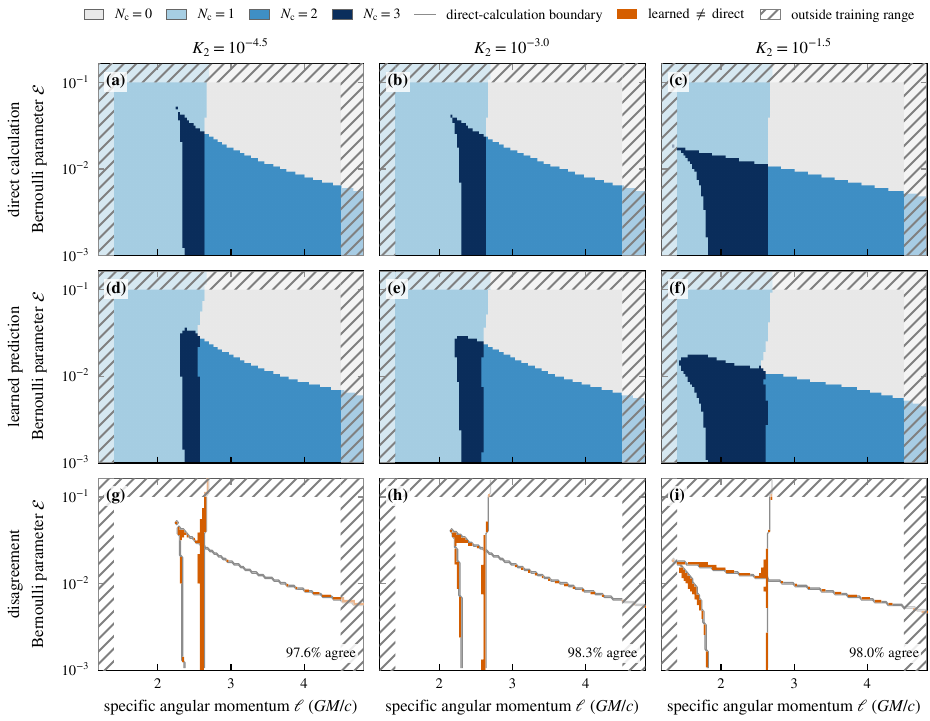}
\caption{Number of admissible critical points after adding the second barotropic pressure term, at fixed $(a_k,K_g,\gamma,\gamma_2)=(0.9,0.02,4/3,2)$, for $\log_{10}K_2=-4.5$, $-3.0$ and $-1.5$. Panels (a)--(c) show the direct calculation, panels (d)--(f) the MLP prediction on the same $120\times120$ grid, and panels (g)--(i) the disagreements on top of the boundaries between families. The figure shows $1.2\leq\ell\leq4.8$ and $10^{-3}\leq\calE\leq10^{-0.8}$, and hatched regions lie outside the training range $1.4\leq\ell\leq4.5$, $\calE\leq10^{-1}$. The MLP agrees with the direct calculation at 97.96 per cent of the displayed points, 98.10 per cent over the full grids and 97.73 per cent of the grid points inside the training range.}
\label{fig:two_pressure}
\end{figure*}

The 8,000 second-pressure models contain 985 with no admissible critical point, 3,809 with one, 1,936 with two and 1,270 with three. On a stratified 2,000-model holdout the MLP recovers $N_{\rm c}$ with 98.20 per cent accuracy, 97.84 per cent balanced accuracy and a macro-$F_1$ of 97.76 per cent. The fast direct count disagrees with the reference in 15 of the 8,000 models. As $K_2$ increases from $10^{-4.5}$ to $10^{-1.5}$, the upper edge of the three-point region moves to lower Bernoulli parameter and the region extends to smaller $\ell$ (Fig.~\ref{fig:two_pressure}), consistent with the falling maximum of $\calE_{\rm c}(r)$ in Fig.~\ref{fig:critical_curves}(b). Within the training range the MLP reproduces this movement of the boundaries, agreeing with the direct calculation at 97.73 per cent of the grid points, and its errors again lie along the boundaries between families. The hatched regions lie outside the training range. They are shown only to illustrate extrapolation and are not used to assess the method.

\section{Discussion}
\label{sec:discussion}

\subsection{Why family-wise regression recovers the complete set}
In sub-Keplerian flow, the Bernoulli parameter and the shape of the critical-energy curve determine how many critical points exist. Angular momentum, black-hole spin and the pressure law change this curve. Within a family the radii vary smoothly away from the boundaries, and the saddle or O-type character follows from their order in the sampled models. This is why the separate neural regressors work well. Each learns the variation of a particular set of radii with the physical parameters. A single large neural network gives slightly better classification of the number, but makes nine to twelve times as many radius errors. The number and radii are particularly difficult to predict where neighbouring critical points approach each other or a point leaves the admissible interval. Equation~(\ref{eq:fold_sensitivity}) explains the large sensitivity of the radius to the Bernoulli parameter near an extremum. Additional direct calculations near these boundaries improve the classifier more than randomly chosen models. Not every uncertain prediction, however, must lie near an extremum. The comparison uses the same directly calculated sample for the methods but does not match the total number of trainable weights. The separate regressors also use all models of their respective families, while the single networks reserve 15 per cent of the sample for validation. We therefore compare the performance of the tested methods rather than attribute the entire improvement to the separation of the families alone.

\subsection{Comparison with tabulated and direct root finding}
\label{sec:discussion_tabulation}
For this inviscid model a fast direct count is the right tool when only $N_{\rm c}$ is wanted. A classical tabulation of $\calE_{\rm c}(r)$ is a strong competitor for the complete set, because the Bernoulli parameter enters only as a level. It reaches 96.5 to 97.9 per cent at numbers of function evaluations that span those used to generate the training sample, below the 99.3 per cent of the staged calculation but not by a wide margin. This separability is special. In more general models with viscosity, cooling, or magnetic fields, the critical conditions can couple the parameters to the global solution, so a single curve per grid point may no longer suffice. A tabulation would then have to cover every parameter, including the energy, at a cost that grows with the dimension. The learned calculation does not rely on the separability, and the same warm-start strategy can be tested in more general models. Once the training and calibration samples had been calculated, it reduced the number of direct function evaluations by about 95 per cent per test model, and every resulting set agreed with the direct calculation.

The initial numerical expense determines when this saving matters. Let $C_0$ be the cost of generating the training and calibration samples, and let $C_{\rm d}$ and $C_{\rm w}$ be the mean costs of a direct and a warm-started search per subsequent model, respectively, in evaluations of $\calE_{\rm c}$. Equating the total costs gives
\begin{equation}
 N_{\rm break}=\frac{C_0}{C_{\rm d}-C_{\rm w}}.
 \label{eq:breakeven}
\end{equation}
For the warm-start experiment, the 19,500 training models and the 3,000 models used to calibrate the count threshold give $C_0\simeq8.14\times10^7$ evaluations. With $C_{\rm d}=3619$ and $C_{\rm w}=182$ from Table~\ref{tab:warm_start}, the initial cost is recovered after approximately $2.37\times10^4$ subsequent models. Including the separate 6,000-model calibration for complete-set rejection raises this estimate to $3.00\times10^4$. These are estimates in function evaluations only. They omit network training, inference, candidate ranking, development experiments and other overheads, so they are not wall-clock break-even measurements.

The speed comparison is relative to the adopted grid-based enumeration. For the potential in Eq.~(\ref{eq:kerr_potential}), $\partial_r\PhiK=(1/r+\Delta'/\Delta-D_{\rm K}'/D_{\rm K})/2$. Thus $\calE_{\rm c}'$ is rational and its zeros can in principle be found algebraically after excluding poles. Partitioning the admissible domain at these extrema could reduce the direct search cost substantially. We have not timed such a solver here. The reported reduction in evaluations should not be interpreted as an advantage over the fastest possible numerical method.

\subsection{Implications for shocked, conductive and magnetised flows}
\label{sec:discussion_applications}
In applications the critical-point set is only the first step. A shocked low-angular-momentum solution needs two saddles whose transonic solutions can be joined by the shock conditions \citep{Chakrabarti1989,DasSarkar2018,Sarkar2018}, and such solutions have been used to model the core radio emission of black-hole sources and the weak-to-moderate X-ray flares of Sgr~A$^\ast$ \citep{Das2022,Mitra2026}. In general relativistic magnetohydrodynamic flows the critical conditions are set by the magnetosonic speeds, and the critical-point structure and the shock location then depend on the magnetisation as well as on the spin \citep{Takahashi2002,Takahashi2006,Mitra2022,MitraDas2024}. Thermal conduction couples the critical conditions to the heat flux, so the transonic solution must be found together with the global integration \citep{Mitra2023}, and post-Newtonian potentials for spinning compact objects change the force balance that sets the critical radii \citep{Nazari2024}. Radiation pressure and magnetic flux also control the thermal balance and stability of the inflow \citep{Abbassi2026}. In such models a direct search can cost far more than here, and the simple separable tabulation of Section~\ref{sec:discussion_tabulation} may no longer be available. These are the models in which a reliable estimate of the number and location of the critical points, followed by numerical refinement, is most useful.

\subsection{Model limitations}
A critical point is not a complete accretion solution. Fig.~\ref{fig:kerr_branches} shows the same three critical points in every panel, but only the solution through the outer saddle at $\dot{\mathcal M}_{\rm out}$ connects large radius to the horizon. This paper does not determine whether a saddle connects the required boundaries, whether two solutions can be joined by a standing shock, or whether the resulting flow is stable. The model is also limited. The distinction between velocity gradients and eigenvalues discussed in Sec.~\ref{sec:character} applies to the present conservative equations. The Newtonian-form Bernoulli relation lets the continued inner solutions exceed the speed of light near the horizon. This is a limitation of those continued solutions in the adopted equations, not a statement about the physical flow at the horizon. Vertical equilibrium, relativistic thermodynamics, viscous transport, radiative cooling, magnetic stresses and retrograde rotation can all change the critical conditions. The learned results apply only inside the sampled range, and a new model or range requires new direct calculations and a new reliability test. The next step is a model in which each direct calculation includes coupled critical conditions and integrations to both boundaries, such as a viscous or trans-magnetosonic flow. In such models viscosity can make the trace of the linearised flow nonzero and allow nodal or spiral-type critical points with nonzero real parts of the eigenvalues, so the character of each critical point may have to be determined separately rather than inferred from its radial order, and the measure of success will be the number of expensive integrations saved.

\section{Conclusions}
\label{sec:conclusions}
We have examined how machine learning can assist the construction of transonic accretion solutions by locating their critical points. Bondi accretion illustrates how a smooth transonic solution is selected. In the sub-Keplerian models, the competition between gravity, pressure and centrifugal support produces families with different numbers of critical points. The gradient of the critical-energy curve determines their saddle or spiral-type (O-type) character. Near an extremum the separation between two neighbouring critical radii decreases as the square root of the distance in Bernoulli parameter from the extremum. The radii consequently become sensitive to small changes in the accretion parameters.

Among the methods tested, the multilayer perceptron gives the best classification results on the original sample, while separate neural regressors for each family give the most accurate radii. Together they recover the complete critical-point set for 99.3 per cent of models in independent catalogues with every radius within 10 per cent of the direct value. This is more accurate than the single neural networks and classical tabulation examined here at comparable numbers of direct training-stage function evaluations. Additional calculations chosen using classifier uncertainty improve the predictions near the boundaries between families. After training and calibration, the MLP and Extra Trees provide starting values that reproduce the reference critical points on the test samples with 18--21 times fewer critical-energy evaluations than the adopted grid-based search. Completeness for an unseen model is not guaranteed. Direct searches remain attractive for small surveys or when only the number of points is required. The usefulness of this approach for more general accretion flows will be determined by how much numerical work it saves when finding the critical points and following transonic or transmagnetosonic solutions between the outer boundary and the black hole.

\section*{Data availability}
The data and code supporting the numerical results will be made available upon reasonable request to the corresponding author.

\section*{Acknowledgements}
R.S. and S.M. acknowledge support from the Department of Atomic Energy, Government of India, under Project No.~RTI4019. The authors used OpenAI ChatGPT and Anthropic Claude for editorial revision and assistance with parts of the analysis and plotting code. GPT-6.2 also assisted with the analytical checks and final LaTeX revision. The physical labels were obtained from the direct numerical calculations, not from the AI tools. The authors are responsible for checking the calculations, code, references and text. The authors declare no conflicts of interest. S.M., A.N., and R.S. contributed to the study conception, analytical and machine-learning methods, validation, interpretation, and manuscript preparation. The calculations use Python, NumPy~\citep{Harris2020}, SciPy~\citep{Virtanen2020}, scikit-learn~\citep{Pedregosa2011}, Numba~\citep{Lam2015}, PyTorch~\citep{Paszke2019}, and Matplotlib~\citep{Hunter2007}.

\appendix
\setcounter{table}{0}
\renewcommand{\thetable}{A.\arabic{table}}
\renewcommand{\theHtable}{A.\arabic{table}}
\section{Method settings and supplementary tests}
\label{app:config}
\begin{table}[!tbp]
\centering
\caption{Settings of the classifiers of Table~\ref{tab:classifiers_main} and the standard radius regressors of Table~\ref{tab:radius_models_main}. ``Not used'' indicates that the method was compared only for $N_{\rm c}$. $k$ is the number of neighbours, $C$ the regularisation parameter of the support-vector machine, $\eta_0$ the initial learning rate and $L_2$ the regularisation strength of histogram boosting.}
\label{tab:config}
\small\setlength{\tabcolsep}{2pt}
\begin{tabular}{@{}L{2.0cm} L{3.15cm} L{3.15cm}@{}}
\toprule
Method & Classifier for $N_{\rm c}$ & Radius regressor\\
\midrule
Logistic regression & standardised inputs, balanced class weights, 1,200 iterations & not used\\
$k$-nearest neighbours & $k=18$, inverse-distance weights, Euclidean metric & $k=14$, inverse-distance weights\\
Support-vector machine (RBF) & $C=12$, automatic kernel scale, balanced class weights & not used\\
Random forest & 450 bootstrapped trees, leaf size 2, balanced class weights & 300 trees, leaf size 2\\
Extra Trees & 500 trees, leaf size 2, balanced class weights & 350 trees, leaf size 2\\
Histogram gradient boosting & 260 stages, $\eta_0=0.08$, 31 leaves, $L_2=0.2$ & 240 stages, $\eta_0=0.07$, 31 leaves, $L_2=0.15$\\
Multilayer perceptron (MLP) & layers 96--96--48, tanh, Adam, $\eta_0=1.5\times10^{-3}$ & layers 96--64--32, tanh, Adam, $\eta_0=1.2\times10^{-3}$\\
\bottomrule
\end{tabular}
\end{table}

\begin{table}[!tbp]
\centering
\caption{Recovery of $N_{\rm c}$ by the MLP inside withheld intervals of parameter space, each removed completely before training. The interior cell is $0.55\leq a_k\leq0.80$, $2.35\leq\ell\leq3.05$, $-3.25\leq\log_{10}\calE\leq-2.45$ and $1.38\leq\gamma\leq1.50$. Accuracies are percentages of the withheld models.}
\label{tab:blocked_main}
\small\setlength{\tabcolsep}{2pt}
\begin{tabular}{@{}L{1.62cm} L{2.25cm} r c c c@{}}
\toprule
\tch{Withheld\\parameter} & \tch{Excluded\\interval} & \tch{Withheld\\models} & \tch{Acc.\\(\%)} & \tch{Bal. acc.\\(\%)} & \tch{Macro\\$F_1$ (\%)}\\
\midrule
Spin & $0.42\leq a_k\leq0.62$ & 3,606 & 99.22 & 99.30 & 99.00\\
Angular momentum & $2.55\leq\ell\leq2.95$ & 2,000 & 97.40 & 98.01 & 97.20\\
Bernoulli parameter & $-3.05\leq\log_{10}\calE\leq-2.65$ & 1,946 & 97.94 & 97.85 & 97.59\\
Adiabatic index & $1.425\leq\gamma\leq1.495$ & 4,725 & 99.22 & 98.78 & 98.98\\
All four & interior cell & 102 & 100.00 & 100.00 & 100.00\\
\bottomrule
\end{tabular}
\end{table}

\begin{table}[!tbp]
\centering
\caption{Prediction of the ordered critical radii by standard regressors trained on the original 13,500-model sample when the true $N_{\rm c}$ is supplied, evaluated on the reference holdout. The columns give the median and 90th-percentile fractional radius error $\epsilon_r$, and the mean absolute error and coefficient of determination of $\log_{10}r_{\rm c}$. Bold marks the best value in each column.}
\label{tab:radius_models_main}
\small\setlength{\tabcolsep}{2pt}
\begin{tabular}{@{}L{2.2cm} c c c c@{}}
\toprule
Regressor & \tch{Median\\$\epsilon_r$ (\%)} & \tch{90th pct.\\$\epsilon_r$ (\%)} & \tch{Mean\\$|\Delta\log_{10}r_{\rm c}|$} & \tch{$R^2$ in\\$\log_{10}r_{\rm c}$}\\
\midrule
Extra Trees & \best{1.49} & \best{8.26} & \best{0.0160} & 0.9989\\
Multilayer perceptron (MLP) & 2.86 & 8.98 & 0.0188 & \best{0.9992}\\
Random forest & 2.44 & 10.19 & 0.0213 & 0.9977\\
Histogram gradient boosting & 2.66 & 9.87 & 0.0217 & 0.9978\\
$k$-nearest neighbours & 6.52 & 24.90 & 0.0460 & 0.9959\\
\bottomrule
\end{tabular}
\end{table}

Table~\ref{tab:config} lists the settings of the methods compared in Table~\ref{tab:classifiers_main} and in the radius comparison of Table~\ref{tab:radius_models_main}. The neural family regressors and the large single network use three hidden layers of 256 SiLU units, the AdamW optimiser with an initial learning rate of $2\times10^{-3}$, cosine learning-rate decay over 300 epochs, and the absolute error in $\log_{10}r_{\rm c}$ as the radius loss. The large single network uses class-balanced cross-entropy for $N_{\rm c}$, a radius-loss weight of 8 chosen over 2 on a training-only validation split, and the best validation epoch. With three independent radius outputs instead of ordered ones it recovers the complete set for $97.66\pm0.37$ per cent of the reference holdout over three seeds, against $97.60\pm0.61$ per cent. The small single network uses the released 96--96--48 tanh layers and the loss weights of a training-only pilot. Both single networks train on 85 per cent of the 19,500 models and keep the epoch with the best complete-set recovery on the remaining 15 per cent, while the family regressors train on all models of their family for 300 epochs. Table~\ref{tab:blocked_main} gives the withheld-interval tests and Table~\ref{tab:radius_models_main} the comparison of standard radius regressors.

\FloatBarrier
\balance
\renewcommand{\bibfont}{\small}
\setlength{\bibsep}{1.5pt}
\bibliographystyle{elsarticle-harv}
\bibliography{references}
\end{document}